\documentclass[%
 reprint,
 amsmath,amssymb,
 aip,
]{revtex4-2}

\usepackage{graphicx}% Include figure files
\usepackage{dcolumn}% Align table columns on decimal point
\usepackage{bm}% bold math
\usepackage{xcolor}
\usepackage{hyperref}
\usepackage{booktabs}
\usepackage{adjustbox}
\usepackage{tabularx,ragged2e,booktabs}
\usepackage{float}

\begin{document}

\preprint{APS/123-QED}
%\preprint{AIP/123-QED}

\title{Position-Dependent response of a SuperCDMS HVeV detector using a MEMS-based calibration system}% Force line breaks with \\

\author{Hope Fu}
\email{hopefu@stanford.edu>}
%\affiliation{SLAC National Laboratory, 2575 Sand Hill Road, Menlo Park, 94025, CA, USA}
 
\author{Aditi Pradeep}%
 \email{aditi.slac@gmail.com}
%\affiliation{SLAC National Laboratory, 2575 Sand Hill Road, Menlo Park, 94025, CA, USA}%

\author{Aviv Simchony}
%\affiliation{SLAC National Laboratory, 2575 Sand Hill Road, Menlo Park, 94025, CA, USA}
\affiliation{SLAC National Laboratory, 2575 Sand Hill Road, Menlo Park, 94025, CA, USA \looseness=-1}

\author{Qihua Wang}
\affiliation{SLAC National Laboratory, 2575 Sand Hill Road, Menlo Park, 94025, CA, USA \looseness=-1}

\author{Caitlyn Stone-Whitehead}
\affiliation{Department of Physics, Colorado School of Mines, Golden, CO, USA}

\author{James L. Ryan}
\affiliation{SLAC National Laboratory, 2575 Sand Hill Road, Menlo Park, 94025, CA, USA \looseness=-1}

\author{Madeleine J. Zurowski}
\affiliation{Department of Physics, University of Toronto, Toronto, M5S 1A7, ON, Canada}

\author{Sidney Stevens}
\affiliation{SLAC National Laboratory, 2575 Sand Hill Road, Menlo Park, 94025, CA, USA \looseness=-1}

\author{Alexis Spence}
\affiliation{SLAC National Laboratory, 2575 Sand Hill Road, Menlo Park, 94025, CA, USA \looseness=-1}
\affiliation{ Department of Physics at North Carolina A\&T State University, 1601 E. Market Street, Greensboro, NC 27411 \looseness=-1}

\author{Betty Young}
\affiliation{Department of Physics \& Engineering Physics, Santa Clara University, Santa Clara, CA, 95053, USA \looseness=-1}

\author{Astrid Anker}
\affiliation{SLAC National Laboratory, 2575 Sand Hill Road, Menlo Park, 94025, CA, USA \looseness=-1}

\author{Taylor Aralis}
%\affiliation{SLAC National Laboratory, 2575 Sand Hill Road, Menlo Park, 94025, CA, USA}

\author{Jadyn Anczarski}
%\affiliation{SLAC National Laboratory, 2575 Sand Hill Road, Menlo Park, 94025, CA, USA}

\author{Zoe Smith}
\affiliation{SLAC National Laboratory, 2575 Sand Hill Road, Menlo Park, 94025, CA, USA \looseness=-1}

\author{Noah Kurinsky}
\affiliation{SLAC National Laboratory, 2575 Sand Hill Road, Menlo Park, 94025, CA, USA \looseness=-1}

\author{Kelly Stifter}
\affiliation{SLAC National Laboratory, 2575 Sand Hill Road, Menlo Park, 94025, CA, USA \looseness=-1}

\author{Giana Perez}
\affiliation{Department of Physics \& Astronomy, Northwestern University, Evanston, 60208, IL, USA \looseness=-1}

\author{Kyle Kennard}
 \affiliation{SLAC National Laboratory, 2575 Sand Hill Road, Menlo Park, 94025, CA, USA \looseness=-1}
 \affiliation{Department of Physics, Stanford University, Stanford, CA 94305, USA}
%\affiliation{Department of Physics \& Astronomy, Northwestern University, Evanston, 60208, IL, USA \looseness=-1}

\author{Enectali Figueroa-Feliciano}
\affiliation{Department of Physics \& Astronomy, Northwestern University, Evanston, 60208, IL, USA \looseness=-1}

\author{Miao Yu}
\affiliation{SLAC National Laboratory, 2575 Sand Hill Road, Menlo Park, 94025, CA, USA \looseness=-1}

\author{Brian Lenardo}
\affiliation{SLAC National Laboratory, 2575 Sand Hill Road, Menlo Park, 94025, CA, USA \looseness=-1}

\author{Daniel Baxter}
\affiliation{Quantum Division, Fermi National Accelerator Laboratory, Batavia, IL 60510, USA \looseness=-1}
\affiliation{Department of Physics \& Astronomy, Northwestern University, Evanston, 60208, IL, USA \looseness=-1}

\author{Elspeth Cudmore}
\affiliation{Department of Physics, University of Toronto, Toronto, M5S 1A7, ON, Canada}

\author{Ziqing Hong}
\affiliation{Department of Physics, University of Toronto, Toronto, M5S 1A7, ON, Canada}

\author{Matthew J. Wilson}
\affiliation{Department of Physics, University of Florida, Gainesville, FL 32611, USA}

\author{Blas Cabrera}
\affiliation{SLAC National Laboratory, 2575 Sand Hill Road, Menlo Park, 94025, CA, USA \looseness=-1}
\affiliation{Department of Physics, Stanford University, Stanford, CA 94305, USA}

\author{Bruce A. Hines}
\affiliation{Department of Physics, University of Colorado Denver, Denver, CO 80317, USA \looseness=-1}

\author{Martin E. Huber}
\affiliation{Department of Physics, University of Colorado Denver, Denver, CO 80217, USA \looseness=-1}
\affiliation{Department of Electrical Engineering, University of Colorado Denver, Denver, CO 80217, USA \looseness=-1}

\author{Rupak Mahapatra}
\affiliation{Texas A\&M University, 400 Bizzell St, College Station, 77840, TX, USA \looseness=-1}

\author{Mark Platt}
\affiliation{Texas A\&M University, 400 Bizzell St, College Station, 77840, TX, USA \looseness=-1}

\author{Manish Jha}
\affiliation{Department of Physics, University of South Dakota, Vermillion, SD 57069, USA \looseness=-1}

\date{\today}% It is always \today, today,

\begin{abstract}
% QETs are important
Cryogenic detectors with Transition Edge Sensor (TES) readout are a widely employed technology in direct dark matter searches, offering well-characterized, low-noise operation and excellent energy resolution. Spatial uniformity of detector response and rejection of irreducible surface backgrounds (those that cannot be mitigated through material selection or fabrication alone) are critical to maximizing the sensitivity of any direct detection experiment. Robust position reconstruction is key to improving this frontier. We report on the deployment of a Micro-Electro-Mechanical System (MEMS)-based cryogenic optical calibration source to steer a focused LED beam across the surface of a two-channel TES-based detector, enabling a position-resolved mapping of its response and physical properties. We demonstrate spatially uniform energy resolution, phonon collection efficiency, and charge transport probabilities across the detector bulk. Near the detector edges, however, energy resolution degrades, consistent with enhanced vibrational coupling at the mechanical clamping points. Similarly, charge transport measurements reveal increased trapping near the edges, which we attribute to crystallographic defects and inhomogeneities at the detector boundaries. We further show that position information encoded in pulse shapes and amplitudes can be extracted from reconstructed quantities to enable event-by-event position reconstruction and fiducial volume definition. By comparing multiple fiducial selection methods based on signal acceptance and surface-event rejection, we establish an optimization framework that maximizes effective exposure for future dark matter searches. 

%Multiple fiducial selection methods are developed and compared, evaluating signal acceptance and surface event rejection to establish an optimization framework for fiducial volume construction that maximizes effective exposure for future dark matter searches.

\end{abstract}

\maketitle

%\tableofcontents

\section{Introduction}
%\adp{Section frozen to send out to CDMS.}
Direct detection experiments have continued to push sensitivities to low mass dark matter candidates through advancements in sensor technology \cite{kennard26, ren21, bui2025, anthonypeterson2024, Barak_2020} and exploration of different target materials \cite{splendor2025, Griffin_2021, Hochberg_2016}. As these experiments approach the sensitivity frontier for sub-GeV dark matter-nucleon and dark matter-electron interactions, understanding and mitigating backgrounds increasingly becomes a key requirement. Background reduction in rare-event searches is typically achieved through a combination of strategies: operation at underground laboratory sites to attenuate cosmogenic radiation \cite{ALBAKRY2027103293, PhysRevD.111.012006, akerib2026measurementmuonfluxsanford}, deployment of passive and active shielding against ambient radioactivity and neutrons, and rigorous selection of radiopure target and construction materials \cite{AKERIB20171, resnova2025}. Despite these precautions, certain radioisotopes (like $^{210}$Pb produced from the decay of radon) can become embedded is the material surface and contribute irreducible backgrounds in the signal region. 

As technological advancements lower detection thresholds, a new background called the Low-Energy Excess (LEE) has been reported across a broad range of sub-GeV experiments \cite{baxter2025, Excess2022, Albakry_2022, nucleus2026}. The LEE is characterized by an exponentially rising event rate below a few hundred eV that has not been accounted for by known radioactive or electronic backgrounds. Numerous mechanisms have been proposed to explain the excess, including stress-induced phonon or charge emission, infrared photon absorption, surface contamination, and micro-fracture events \cite{baxter2025, tesseract_2024}. Among these, stress-related energy release concentrated near detector surface and edges is a particularly compelling hypothesis which can be verified and suppressed in analysis with event-by-event position reconstruction. Thus, surface background rejection is paramount to advancing dark matter sensitivity beyond the current state-of-the art.

In general, the establishment of a fiducial volume in which events near surfaces and edges can be rejected is a well-known strategy used in direct detection experiments for mitigating both surface backgrounds and spatially inhomogeneous excess populations. This method of background rejection often needs to be balanced in parallel with maximizing signal passage fraction (the fraction of signal events retained after selection cuts), thereby necessitating precise optimization strategies to establish fiducial volumes. In cryogenic semiconductor detectors, where ionization-based depth reconstruction \cite{ALBAKRY2027103293, kennard26} is not always available, alternative methods for spatial event localization are needed. Position reconstruction in such devices can be calibrated through the use of a directed optical calibration source. A Micro-Electro-Mechanical System (MEMS)-based cryogenic optical calibration system \cite{mems2025} can be used for this purpose, whereby an electrostatically steerable mirror directs photons to targeted locations on the detector surface. By scanning known positions and correlating the resulting signals with measurable pulse-shape quantities, a complete position map of the detector response can be constructed, enabling event-by-event position reconstruction during physics data-taking. 

In this work, we present the first deployment of this MEMS-based optical calibration source on a SuperCDMS HVeV (High Voltage, eV-resolution) detector \cite{kennard26, ren21}. This class of detectors has demonstrated single electron-hole pair resolution and has been used to place competitive constraints on sub-GeV dark matter interactions \cite{hvevdm2026, hvevdm2025}, making it an ideal target to study position-sensitive background rejection techniques. The remainder of this paper is organized as follows. In Sec.~\ref{sec:exp}, we describe the experimental setup. Sec.~\ref{sec:data_acq} presents our data acquisition methods. In Sec.~\ref{sec:det_sims}, we describe the detector response simulation framework. In Sec.~\ref{sec:det_resp}, we compare the simulations to experimental data to develop a physical understanding of the spatial signatures. Sec.~\ref{sec:position} introduces and evaluates several position reconstruction quantities enabled by this calibration tool. Finally, in Sec.~\ref{sec:results}, we discuss expected benefits of using the techniques developed in this study to improve the energy sensitivity of dark matter experiments.% {\color{red}  and event reconstruction approach and describes the principal features observed in the position-dependent detector response. }

\section{Experimental Setup}\label{sec:exp}
%\adp{Section frozen to send out to CDMS.}
% MEMS + HV figure
\begin{figure}[t!]
    \centering
    \includegraphics[width=3.1in]{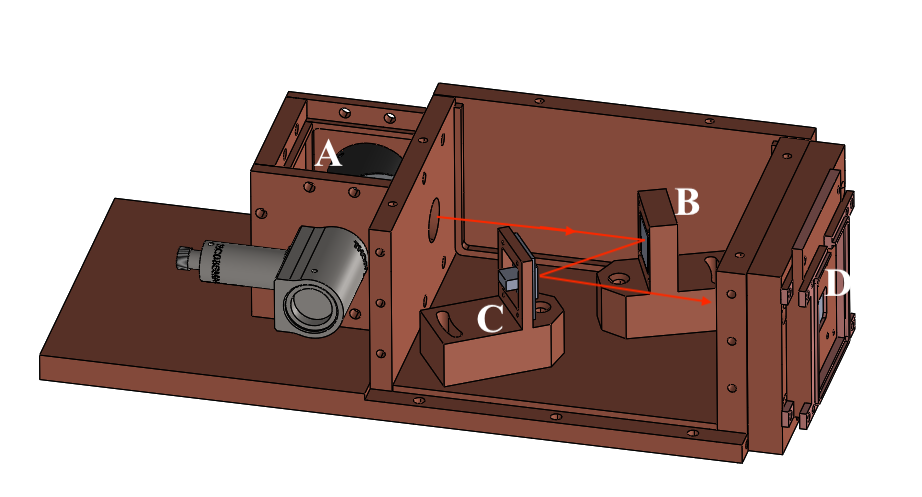}\\
    \includegraphics[width=3.1in]{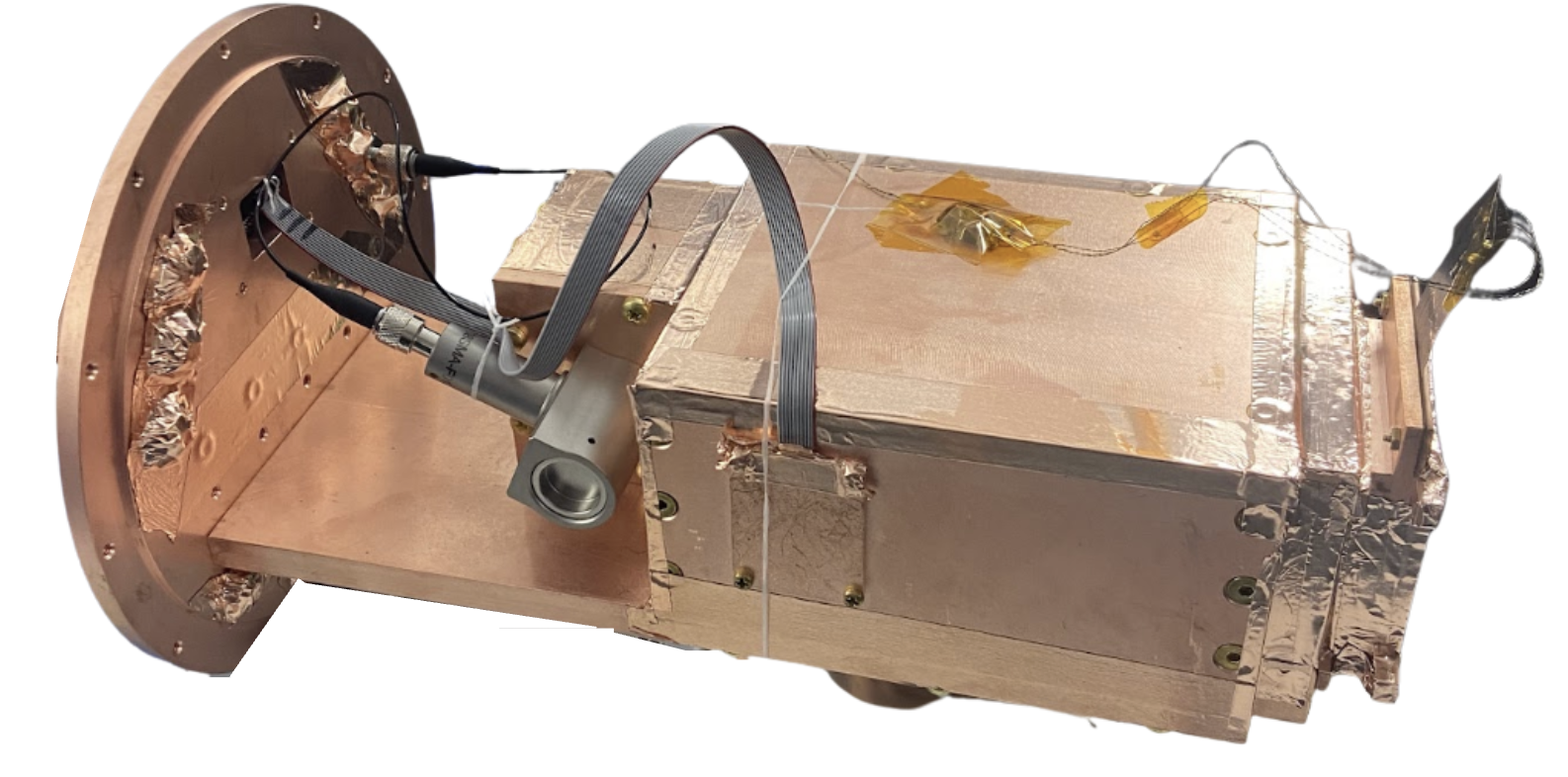}\\
    \caption{\textbf{Top:} Solidworks CAD model of MEMS module (version 2) and detector test assembly, showing (A) a focusing unit (B) a stationary mirror (C) a MEMS mirror and (D) the location of the 1~cm$^2$ HVeV detector. \textbf{Bottom:} Photograph of the actual assembly mounted to a 5''-diameter flange for mounting in a light-tight magnetic shield made of Cryoperm.}
    \label{fig:setup}
\end{figure}

% HVeV
The detector investigated here, referred to as ``NFC'' (Northwestern-Fermilab C), is a 1~cm~$\times$~1~cm$~\times$~4~mm-thick silicon SuperCDMS HVeV detector that was characterized and calibrated previously at a surface facility at SLAC \cite{kennard26}. In that work, the NFC detector demonstrated single-charge sensitivity with sub-eV energy resolution, and $\sim$45\% overall phonon collection efficiency. Like other SuperCDMS HVeV detectors, the NFC detector is operated with a substrate voltage bias (typically $\sim$~50-100 V) to take advantage of the Neganov-Trofimov-Luke (NTL) effect whereby phonon signals are amplified proportional to the applied voltage \cite{neganov1985, Luke1988}. This amplification scheme enables single-charge energy resolution and effectively reduces the detection-energy threshold for dark matter searches. 
The NFC detector consists of W/Al \textbf{Q}uasiparticle-trap-assisted \textbf{E}lectro-thermal-feedback \textbf{T}ransition Edge Sensors (QETs) \cite{irwin95qet} patterned on to one side of a high-purity, (100) Si substrate with $\rho >10~k\Omega$, covered with 40 nm thick SiO$_2$ layer on both sides. The detector is read out as two equal-area ``inner'' and ``outer'' channels, giving us the ability to discriminate between events occurring near detector edges vs. in the bulk. %Ref. \onlinecite{kennard26} describes the characterization and calibration of this devicecat a surface facility at SLAC, where the device provided sub-eV energy resolution and $\sim$45\% overall phonon collection efficiency. 

%\mz{I recommend restructuring this slightly so we describe the components from innermost to outermost - so detector, MEMS, shielding, fridge, readout}\by{I think I fixed this below - Maddy, does it look better now?}

The NFC detector was mounted in a light-tight copper housing, in a custom holder designed to contact the detector only at its corners to reduce phonon losses \cite{simchony24}. %\mz{it would be nice to include a picture of the detector in its housing if we have a nice one}. 
The detector mount was directly attached to the output port of a custom-built MEMS calibration apparatus, as shown in Fig.~\ref{fig:setup}. The full package contains a focusing unit, defined by a pair of off-axis parabolic (OAP) mirrors, a stationary mirror used to fold the optical path, and a steerable MEMS mirror \cite{tabassum25} that delivers focused light over a 3~cm $\times$~3 cm scanning area at the detector port (see ``D'' in Fig.~\ref{fig:setup}). The MEMS mirror is steered via DC-biased electrostatic actuators sent through Mirrorcle Technologies' MiniMZ driver, for point-to-point scanning using a custom Python control script. 

The combined MEMS-based calibration system + detector unit was placed inside a cylindrical magnetic-shield made of 1~mm-thick Cryoperm attached to a 5'' diameter copper lid. The interior of the cylindrical shield was coated in a black IR absorbing coating, consisting of a mixture of silica powder, carbon powder, and SiC macro grit in stycast epoxy to absorb any stray light inside the system \cite{barends2011}. The entire payload weighed approximately 11 lb. It was installed on the mixing-chamber stage of an Oxford ProteoxMX dilution refrigerator operated at  %in a ground-level facility at SLAC. The MC was operated 
$\sim$15~mK. Copper braids and straps were used to ensure excellent thermal contact between the shield walls, the can lid, and the mixing chamber plate. For the work described in this paper, the detector was unintentionally mounted $\sim 5\%$ off-center in its holder, leading to a slight variation in pulse shape amplitudes for equal-energy photon events across the detector face, as noted in the next section. %(or Fig.xx).
%The HVeV housing is connected to a copper assembly containing the MEMS mirror inside as shown in Fig.~\ref{fig:setup}.
 %The MEMS calibration system with the NFC detector attached on one end was mounted inside of a magnetic and IR shielding can, made of a copper lid and 1~mm thick Cryoperm body, weighing approximately 11 lb. The interior of the shielding can was coated in a black IR absorbing coating, consisting of a mixture of silica powder, carbon powder, and SiC macro grit in stycast epoxy to absorb any stray light inside the system. REF:
%https://clelandlab.uchicago.edu/pdf/barends\%20infrared\%20light\%20loss\%20apl\%202011.pdf. The can was installed on the mixing-chamber stage which was held around 15 mK. Copper braids and straps were used to improve thermal contact between the can and the mixing chamber plate. 

%The TES 
In the work reported here, the detector QET (TES) signals were carried by NbTi twisted pairs to a Superconducting QUantum Interference Device (SQUID) series array chip on the cold-plate stage ($\sim$150 mK) of the cryostat. The TESs were operated under voltage-bias, using  negative electrothermal feedback \cite{irwin95etf}, with $\sim$5 m$\Omega$ shunt resistors located near the SQUID chips. Digitization and readout, as well as TES and SQUID biasing and control, were performed with a SuperCDMS Detector Control and Readout Card (DCRC) \cite{hansen10}. The external high voltage (HV) for the HVeV  detector was generated by an ISEG isolated HV power supply.

Monochromatic light sources at room temperature were coupled to the MEMS-based calibration system at $\sim$15~mK using optical fibers of diameters 100 $\mu$m (from 300~K to 4~K) and 10~$\mu$m (from 4~K to the mixing chamber). The light sources used were discrete \textit{Thorlabs} fiber-coupled LEDs with wavelengths of 625~nm and 810~nm. The full optical path of the MEMS-based set-up delivered a $\sim$100~$\mu$m-diameter ($4\sigma$) beam spot on the surface of the NFC detector for 625~nm photons. The fiber-coupled LEDs were controlled using \textit{Thorlab}'s LED drivers via external modulation with $\mu$s-scale pulses generated using a \textit{Liquid Instruments Moku: Pro}. During operation, part of the modulation pulse signal was sent to the DCRC to record an external trigger which was later used to tag photon calibration events in the raw data files.

% V3 description, if we use OLAF22

\section{Data Acquisition and Processing}
\label{sec:data_acq}
%\adp{Section frozen to send out to CDMS.} 
The surface of the NFC detector was scanned with LED photon pulses using the MEMS-mirror in point-to-point scan mode. This was done by applying a voltage to steer the mirror to specific X- and Y- detector ``pixel'' locations %directions using the MEMS driver. Light from the LED was directed at each (X,Y) detector coordinate (or ``pixel'') 
for either 30 or 60 seconds, depending on the operating mode. At each pixel, a set of consecutive 200 ms-long time-stream traces, separated from each other by 50 ms, were collected while the LED was pulsed at either 10 or 20 Hz. An external trigger (TTL) was recorded every time the LED was pulsed. This approach yielded 2 or 4 distinct LED pulse events respectively per 200 ms trace. %that was collected with a fixed wait time of $\mathcal{O}(\sim 250~{\rm ms})$ between consecutive traces. This gives us $\sim$500 - 1000 triggered pulses per data set. 
The LED light was then directed to a new pixel location, using one of three
%After data acquisition, the LED light is directed to a new pixel whose coordinates are determined by one of the three 
MEMS scan modalities, described below:
\begin{enumerate}
    \item Horizontal scans steered the MEMS beam sequentially along the X-axis of the detector surface for each detector Y-coordinate value until the full detector surface was sampled. This scan mode preserved calibration pulse time information and was particularly useful for extracting pixel-based position resolution. 
    \item Random raster scans were performed by sampling uniformly random (X, Y) coordinate pairs across the surface, thus removing any time-dependence introduced by the scan order.
    \item  Poisson scans were done by generating X- and Y- coordinates from previously generated fine scans of the surface using the Poisson disk sampling technique \cite{poissonsampling}. This method effectively increases scan pixel density in regions with interesting features, while down-sampling elsewhere, thereby optimizing the spatial resolution budget across the detector surface. Scans ranged from coarse surveys lasting days to fine scans lasting weeks.%, with a best-demonstrated pixel resolution of \adp{xx mm}.
\end{enumerate}

The external trigger information recorded by the DCRC was used to search for HVeV signals coincident with an LED flash in each 200 ms continuous waveform trace. The triggered pulses were then extracted and fit with an Optimal Filter (OF) \cite{NxM2026} that  used a nominal average pulse template to determine the signal pulse amplitude (OFL\_A) and arrival time relative to the LED trigger (OFL\_time).  

Separate calibration data sets using the MEMS-based calibration system were obtained for three detector voltage biases: 0 V, 50 V and 100 V. Event selection cuts and post-acquisition corrections were applied to the MEMS calibration data to remove poor quality events resulting from environmental or other noise sources. Events retained after applying these data cuts, were used to convert all position coordinates to physics length unit (mm). The details of all cuts, corrections and unit conversions are described in Appendix \ref{sec:data_sel}. Events that passed all of the selection criteria and corrections defined became the starting population for all further analyses, described in Sec. VI and beyond.

\section{Detector response simulations}
\label{sec:det_sims}
%\adp{Section frozen to send out to CDMS.}
To validate the measured detector response presented in the next section, simulations of photon energy deposition in the silicon substrate of the NFC detector and the subsequent phonon energy collection in the inner and outer W/Al QET channels were performed using Geant4 Condensed Matter Physics \cite{G4CMP} (G4CMP). The simulations were also used to understand the origin of non-uniformities in the measured heat maps by trying to identify which parameters, when varied, reproduced the observed effects. The design of these simulations is summarized below with more details given in Appendix~\ref{apdx:sim2data}.

The simulation geometry consisted of a 1~cm $\times$ 1~cm $\times$ 4~mm-thick Si crystal with orientation [100], QET channels, bond pads for each channel, the Al grid on the backside of the device for applying HV, and the Cu holder in contact with the device. The Al collection fin implementation was based on the photolithography mask file used to fabricate the QET channels \cite{kennard26}. The 20~nm-thick Al grid on the backside of the detector has $5$\% coverage and is a known source of phonon loss. The remaining geometric consideration concerns energy loss from the substrate into the Cu mounting frame of the detector holder. However, comparisons with experimental data suggest this loss is negligible. %; for the initial simulations reported here this generic energy loss term is set to $20$\%, as discussed briefly below.
\begin{figure*}
    \centering
    \includegraphics[width=7in]{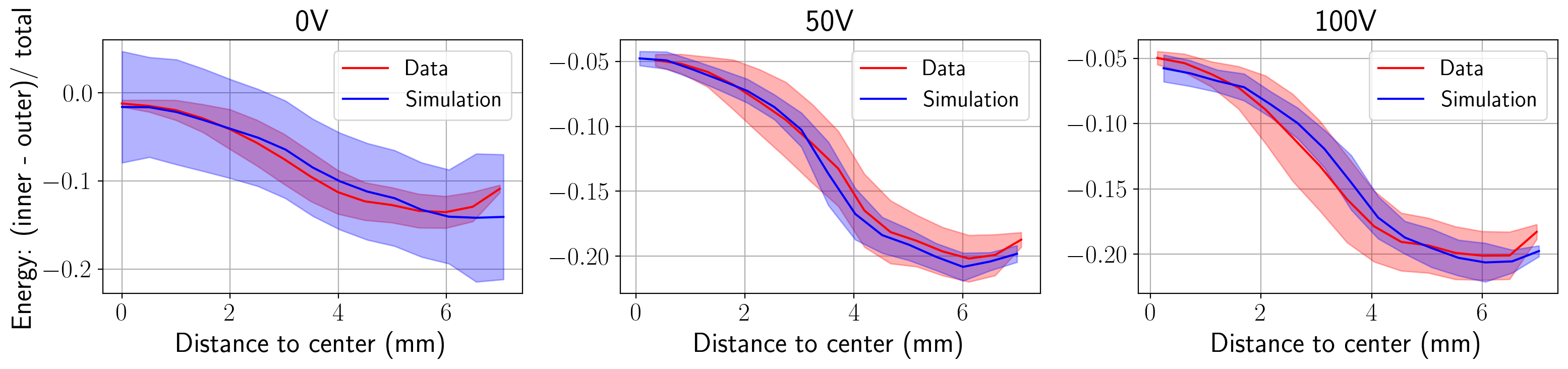}
    \caption {One-dimensional radial distribution for the difference between phonon pulse amplitudes for the inner vs. outer QET channels, for three NFC detector bias conditions (0~V, 50~V and 100~V), showing good agreement between the generated simulations (blue) and data (red). The shaded regions correspond to the standard deviation of all measurements in each bin. Note that a constant vertical shift is applied to the simulation results to match the mean fractional difference in data for a more direct comparison. This offset in the simulations relative to the data is likely caused by unequal drift in the bias points of the two channels, caused by slowly varying parasitic loads.}
    %\textbf{Top row}: Simulation. The kink in the simulation results at 0V comes from phonon reflections at the sidewalls averaged with the 5~mm radius at the corners of the device, deviating from the solid angle based trend corresponding to the 90\% phonon absorption probability. 
    %\textbf{Bottom row}: Experimental data, after applying analytical position reconstruction and passage rate cuts, for the same conditions used in the simulation. 
    %\csw{error bars are currently std deviation, placeholder for now (Hope working on it). If this stays, this is due to the fact that the transmission probability into the film is 90\% at 0V and there are a factor of 50 to 100 less phonons, so the simulation is more sensitive to changes in the position and statistical fluctuations respectively.}}
    \label{fig:oneDsimcomp}
\end{figure*}

In the simulation, when a photon ($E_{\gamma}$) is absorbed by the Si ($\Delta$ = 1.22 eV) an electron-hole pair is created; the electron and hole are assumed to have equal kinetic energies $K.E.= (E_{\gamma}-\Delta)/2$. As the electron and hole traverse the Si, they scatter within the lattice, producing phonons. We use the acoustic mismatch model (AMM) \cite{KaplanAMM} to calculate phonon transmission probability at the interfaces between Si and the Al and $\alpha$-W QET films, and use the Kozorezov values \cite{Kozorezov} for phonon lifetime to determine the probability of phonon absorption for a given film thickness. 

Each QET is predominantly 600~nm-thick Al energy-collection films in direct contact with the Si substrate.  The actual QETs have 92\% Al coverage but are modeled here assuming 100\% Al coverage.
The two 200~$\mu$m~$\times$~200~$\mu$m bond pads for each QET channel are modeled as 40~nm-thick $\alpha$-W in direct contact with the Si. The simulations simplify the bond pad interface to be completely Si/$\alpha$-W. The phonon absorption probability at the $\alpha$-W interface was calculated to be 38\%, applying the acoustic mismatch from the material properties \cite{10.1063/1.5131768} and phonon lifetime \cite{Chen2019Tungsten}. The absorption at the Al surfaces was calculated using the phonon lifetime, phonon energy, and film thickness. The probability that a phonon is transmitted into the Al is determined by starting at the theoretical maximum of 93.5\% (AMM) and tuning down to match the experimental data. The resulting transmission probabilities to reproduce the energy sharing between channels for 0~V, 50~V, and 100~V are 90\%, 50\%, and 35\%, respectively. The changing absorption probabilities are attributed to differences in the properties of the phonons propagating in the detector when operated at HV compared to 0~V. %\hf{quick question, are these probabilities mostly dependent on thickess or just cover area? }. 

%\begin{table}[h]
    %\centering
    %\caption{Calculated probability $P$ for phonon absorption for $\alpha$-W 40~nm thick. Note: The actual W-TES film is predominantly (but not exclusively) $\alpha$ phase.}
    %\begin{tabular}{|c|c|c|l|}\hline
         %Material&  Thickness& P &Implementation\\\hline
        % Al&  600 nm& 0.77 &QET Collection Fins\\\hline
        % Al&  20 nm& 0.05 &Backside grid electrode\\\hline
         %$\alpha$-W&  40 nm& 0.38 & Bond Pads \\ \hline 
   % \end{tabular}
    %\label{tab:pvals}
%\end{table}

The simulation also accounts for phonon signal amplification due to the Neganov-Trofimov-Luke (NTL) effect \cite{Neganov1978, Luke1988, neganov1985}, whereby electrons and holes drifted through an applied external electric field gain additional energy $eV_{\rm bias}$ before arriving at their energy collection electrodes. The results of this simulation are compared to the data in Fig.~\ref{fig:oneDsimcomp},which shows good quantitative agreement for the signal energy partition as a function of radial distance from the detector center. Further discussion can be found in Appendix \ref{apdx:sim2data}. %The results of this simulation are captured in the top row panels of Fig.~\ref{fig:OF_diff} and Fig.~\ref{fig:time_diff}.

%\begin{figure}
%    \centering
%    \includegraphics[width=5in]{figs/MEMS_2x3_heatmap.pn}
%    \caption{\csw{PLACEHOLDER Holder loss sim outer-inner (Needs to be flipped). Do we want slices compared to data or just outer-inner heatmap? Will make units eV}}
%    \label{fig:placeholder}
%\end{figure}
%\csw{Caitlyn}

%Plots

%\begin{itemize}
%    \item Holder/ A
%\end{itemize}

\section{Detector response and calibration}
\label{sec:det_resp}

\begin{figure*}
    \centering
    \includegraphics[width=0.305\linewidth]{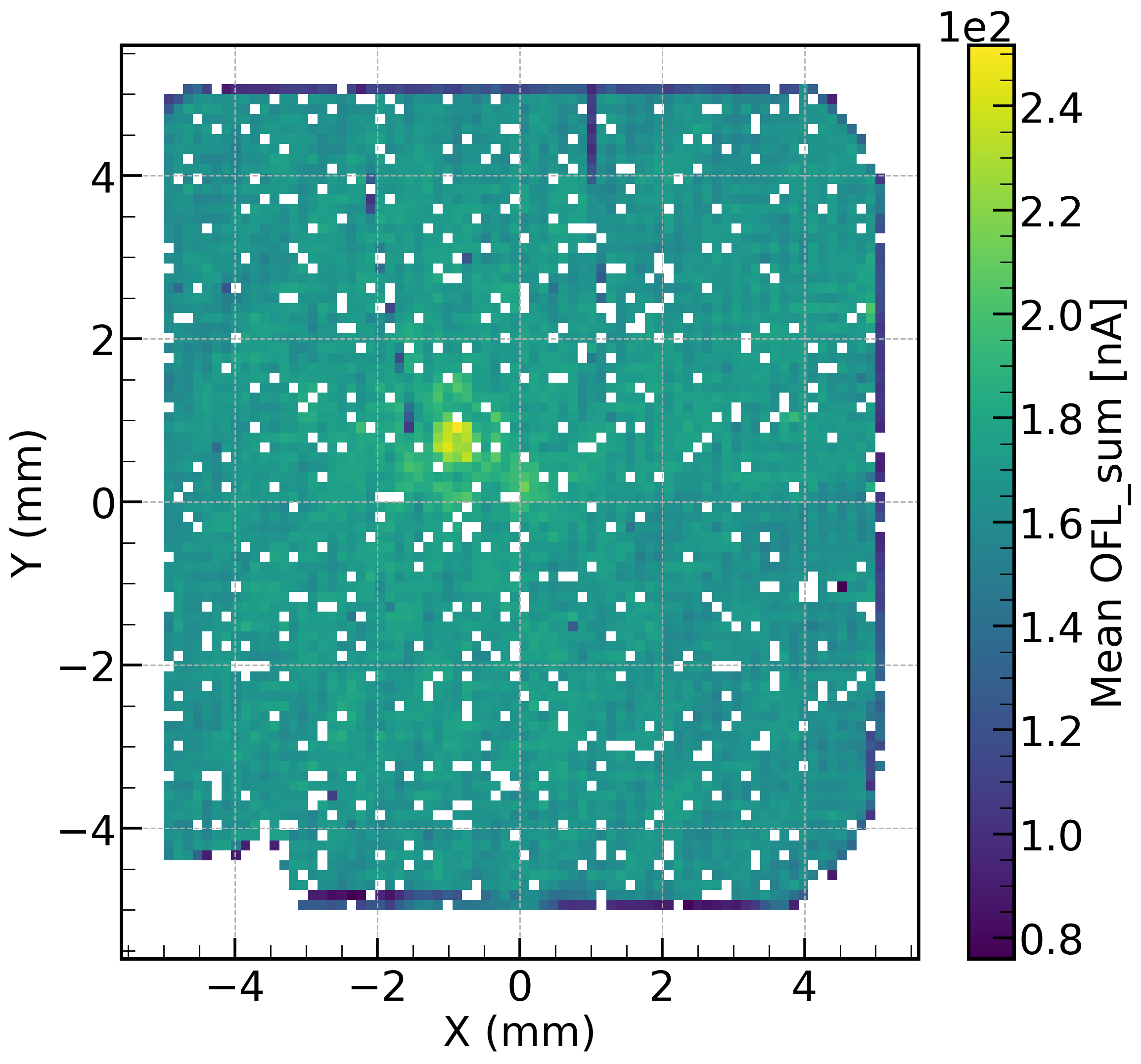}~
    \includegraphics[width=0.31\linewidth]{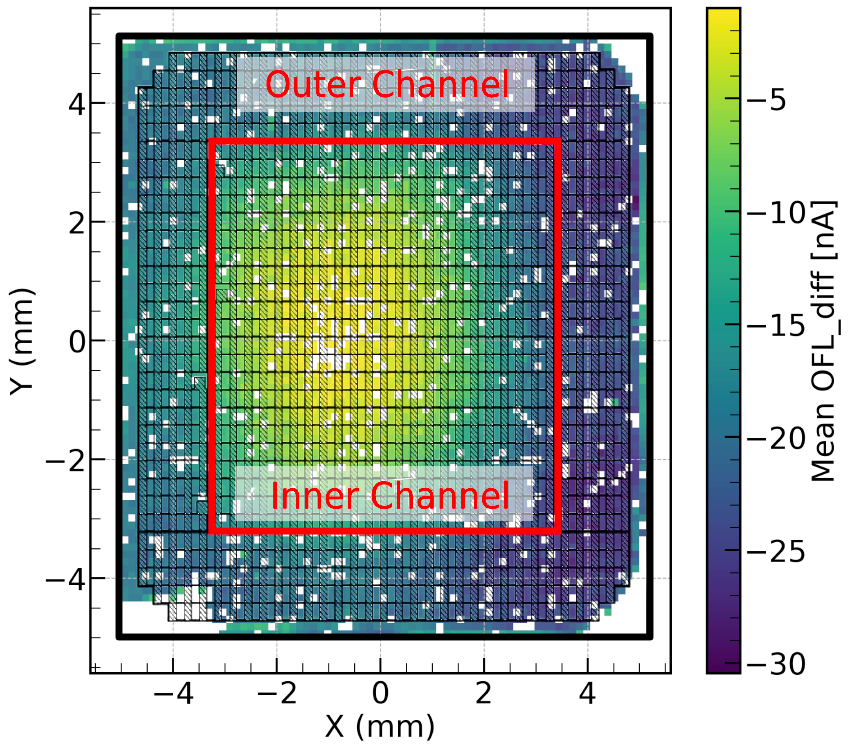}~
    \raisebox{0.9cm}{\includegraphics[width=0.33\linewidth]{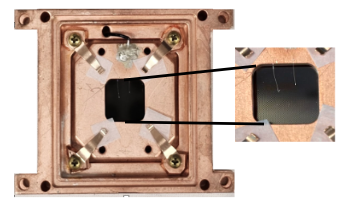}}
    \caption{Heatmap of the sum (\textbf{left}) and difference (\textbf{middle}) of OFL\_A for the two NFC detector channels after the application of the ``off-chip" cut. The detector channel mask used in fabrication is overlaid in the middle plot for comparison with the reconstructed channel map. Distinct physical features clear in the images include: the rounded corners of the detector holder, the detector edges, wire bonds (small stripes at the top), and cigarette paper (used for electrical isolation) that obscures the bottom left corner of each image. The bright spot in the left plot is likely from a chromatic aberration in one of the optical components. \textbf{Right}: Photograph of the mounted NFC detector used for these measurements. The chip (appears black here) is mounted in an OFHC copper housing. The piece of cigarette paper and the two Al(Si) wirebonds captured in the heat maps are clearly visible in the enlarged portion of the photo.}%\by{need to keep aspect ratio correct for the photo}}
    \label{fig:sum_diff}
\end{figure*}

To validate the detector response in each run, we first examined the pixel-averaged sum of OFL\_A in the inner and outer channels as a function of X- and Y- locations of each illuminated pixel relative to the center of the detector. The results are plotted in Fig.~\ref{fig:sum_diff}, where we show that the amplitude sum (proportional to the total energy collected in the detector) is essentially independent of the interaction site across the substrate surface, and that there is a relative offset of $\lesssim$ 1~mm between the center of the detector and the center of its Cu mount. Other localized features that are clearly resolved in the figure include two detector wirebonds and a protruding piece of cigarette paper that partially obstructs the optical path. 

The bright spot near the detector origin we attribute to an unknown optical defect in the experimental set-up. Measurements performed at three different photon wavelengths (365 nm, 530 nm and 625 nm) indicate that both the presence and spatial extent of this feature are wavelength-dependent. Furthermore, the feature is not reproduced with other MEMS-based calibration systems, suggesting a chromatic aberration in one of the optical components of the specific unit used in this measurement as the likely cause. A detailed characterization of this effect is left to future work.
%A photograph of the mounted detector where both these features are clearly visible is shown in Fig.~\ref{fig:off_chip}, for comparison.

The difference and ratio of the OF amplitudes, pulse start times and pulse shapes between the inner and outer detector channels are good metrics of event position. Since the OF-derived amplitude is proportional to the energy collected in each channel, and the pulse start time is proportional to the arrival time of phonons from the interaction site in the substrate, channel-wise differences between these quantities both on an event-by-event and pixel-by-pixel basis provide position information. Fig.~\ref{fig:oneDsimcomp} compares the pixel-averaged OFL\_A difference between the two channels binned over radial distance from the detector center to the equivalent simulations of phonon propagation and absorption in each channel modeled with G4CMP, described in Sec.~\ref{sec:det_sims}. The simulations show good agreement with the data, confirming consistencies in the modeling of phonon and charge transport at any given event location in the detector. The agreement between simulation and measurement confirms that simulation-based modeling tools can serve as a reliable guide for future detector design, allowing device parameters to be optimized toward a target response before committing to fabrication. 

Similarly, for pulse templates aligned at a fixed trigger point, the OF fit returns a time delay (with 1.6 $\mu$s binning) that captures how quickly the pulse begins relative to this template. This time delay is proportional to the difference in phonon arrival times, and therefore the pixel-wise difference in this quantity between the inner and outer channel also captures position information within the limited timing resolution (see Appendix~\ref{apdx:sim2data} for more information). We do not discuss any cuts based on the time delay further, as the limited timing resolution of this device results in poor overall fiducial selection performance for cuts based on this parameter. %A quantitative analysis that takes these effects into account is included in Section V \hf{I guess it's Sec VII now}.}

A small gradient along the horizontal axis of the experimental data is evident in the middle panel of Fig.~\ref{fig:sum_diff}. The orientation of this gradient flipped when the detector was rotated between %the 0 V and HV-bias data sets, 
two experimental runs, confirming that the gradient was not an artifact associated with the MEMS-based calibration system itself. It is known that imperfect detector mounting can result in asymmetric stresses applied to the detector, resulting in non-uniform phonon loss or stress-induced excess phonon generation in the crystal. While the difference between the spatial distributions of the energy response shown in Fig.~\ref{fig:sum_diff} can be modeled by assigning different fractions of the $20\%$ energy loss to the left- and right-sides of the mounted detector, phonon loss from imperfect mounting schemes do not fully reproduce the observed gradient in timing parameters in the simulations. Other potential explanations of the observed asymmetry include possible non-uniformities in the $T_c$ of the QET films, or %\by{this LEE comment is perhaps too big a stretch to be useful unless we have additional info on why this is 'ex[ected'} an LEE-like source of excess phonon-production at some spatial locations of the crystal.
anomalous localized sources of phonons in the detector substrate. Follow up studies to determine the underlying cause of this effect will be explored in future work.

The spatially-resolved calibration capability enabled by the MEMS-based calibration system provides a powerful diagnostic tool for characterizing and correcting non-uniformities in detector response, and for evaluating the position dependence of intrinsic detector parameters in detail informing improved sensor design and instrumentation choices for the next generation of dark matter detectors. %We demonstrate this through two broad examples. In Sec.~\ref{sec:rel_cal}, we present a novel technique that leverages the event position information provided by the optical MEMS calibration setup to correct for differences in intrinsic channel response. This method overcomes a key limitation of current calibration approaches that lack access to position-dependent information. In Sec.~\ref{sec:energy_cal}, we present a position dependent modeling of detector response. 

\subsection{Response modeling} 
\label{sec:energy_cal}
%Being single charge-sensitive, t
The total phonon energy measured for each event in the NFC detector is proportional to the number of charge carriers generated per photon absorbed, amplified by the NTL effect. Charge transport through the crystal is subject to trapping at impurity sites and impact ionization, both of which may influence the measured energy spectrum in a position-dependent manner. A comprehensive model that accounts for these effects \cite{Wilson_2024} is used to fit the final reconstructed energy spectrum for photon interactions at each pixel. 

\textbf{1. Energy resolution vs. position}
% 100V

The detector energy calibration is extracted by applying the detector response model to the calibration spectrum of Fig.~\ref{fig:ct_ii_probabilities}, after applying the data quality cuts described in Appendix~\ref{sec:data_sel}. A raw amplitude-to-energy calibration factor is obtained from the measured amplitude of quantized electron-hole peaks in the measured phonon energy spectrum, assuming the total phonon energy $E_n$ of a single event includes both prompt and NTL contributions given by:
\begin{equation}
    E_{n} = n_e \cdot V + n_{\gamma} \cdot E_{\gamma},
\label{eq:Etot}
\end{equation}
where $n_e$ is the number of electron hole-pairs produced by an LED event, $V$ is the applied detector substrate bias, $E_{\gamma}$ is the (known) incident photon energy, and $n_{\gamma}$ is the number of photons emitted per pulsing of the LED.  Since the data is generated pixel-by-pixel, a common calibration factor is measured from a combined fit and then applied commonly across pixels. %\by{I do not see where in the text we reference Fig. 9. We should include the CTII discussion (below) when we do that} \by{the mobility parameters, etc are not things we actually evaluated here, correct (?) so we should slightly edit the text below} 
In addition, an estimate for parameters related to charge transport in the bulk and surface is derived by using a model that accounts for charge-trapping, impact ionization and surface trapping \cite{Wilson_2024}. The model performs a simultaneous fit for a calibration factor, the mean number of photons and probabilities of charge trapping, impact ionization and surface trapping.

A negative log likelihood (NLL) fit was performed on the 100~V data for each pixel and a $\chi^2$ based on Poisson statistics was calculated to obtain an additional goodness-of-fit metric. A quality cut was defined to remove all fits that had an NLL or $\chi^2$ outside the two sigma region of the overall distribution based on a Gaussian fit. A total of over 4200 pixels out of a total of 4765 pass this selection criteria and were used to study the spatial variation of the fitted results.

From the full set of fit parameters, we highlight several that exhibit notable spatial trends. The middle panel of Fig.~\ref{fig:ct_ii_probabilities} shows the mean detector energy resolution as a function of binned radial position. The resolution degrades %by approximately \adp{xx\%} 
towards the detector edges relative to the interior. We attribute this to increased mechanical coupling to the housing at the clamping points, which introduces excess vibrational noise relative to the unconstrained central region of the detector. The mean fitted resolution across the detector surface is 5.33 eV which is worse than the 0.6 eV resolution reported previously for the same device \cite{kennard26}. The worsening of the resolution is related to vibrational coupling from the pulse-tube coolers of the dilution fridge. In the previous work, this was mitigated by mounting the set up on a vibration isolation stage, but the weight load offered by the full MEMS-based calibration system exceeded the load bearing specifications for the stage and therefore, the system was mounted directly on to the MC plate.%  \hf{(Do we need to talk about all the other parameters?)} \mz{I think so}

Similarly, the spatial distributions of the charge trapping, impact ionization and surface trapping probabilities, shown in Fig.~\ref{fig:ct_ii_probabilities}, are largely uniform near the center of the detector surface, consistent with a homogeneous crystal interior. An apparent reduction in charge trapping probability is observed near the detector center, likely attributable to localized heating from repeated returns to the central control point on the device during scans to obtain a reference point. %\adp{and was confirmed by the verifying that a consequent variation in detector baseline current is observed during these times - need to confirm that this is also true in HV data, it was true in 0 V data}. 
Near the detector edges, however, the charge trapping and surface trapping probabilities are noticeably enhanced which is attributable to elevated defect densities and crystallographic non-uniformities in the vicinity of the physical device boundaries. In contrast, the impact ionization probability remains approximately constant spatial distribution. This behavior is consistent with the physical picture in which impact ionization requires a sufficient population of energetic charge carriers; in the interior, carriers traverse longer drift paths and undergo more frequent scattering, increasing the probability of secondary ionization, whereas near the edges, competing trapping mechanisms may deplete/enhance the carrier population before impact ionization can occur. 

\begin{figure*}
    \centering
    \includegraphics[width=0.32\linewidth]{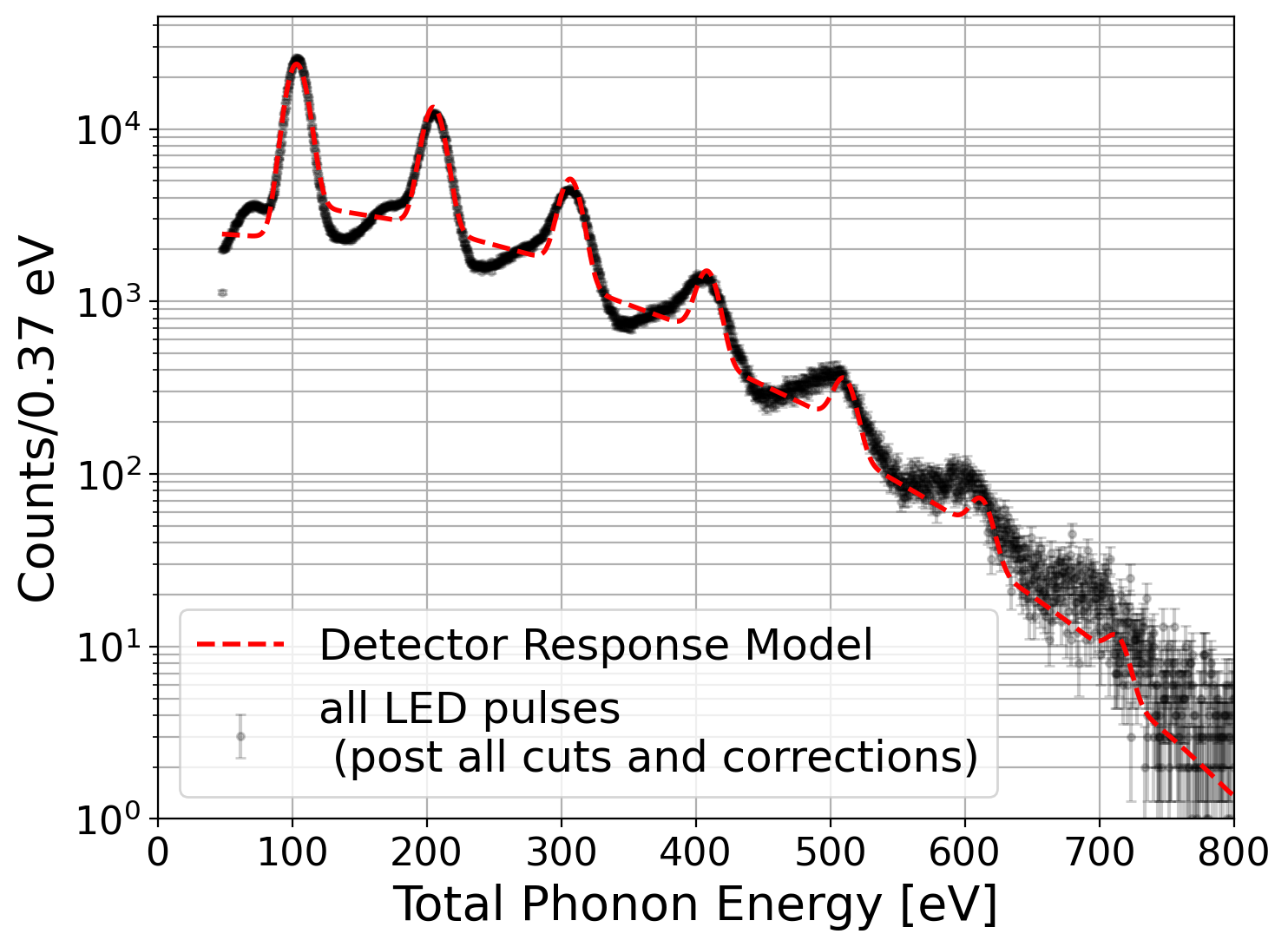}
    \includegraphics[width=0.32\linewidth]{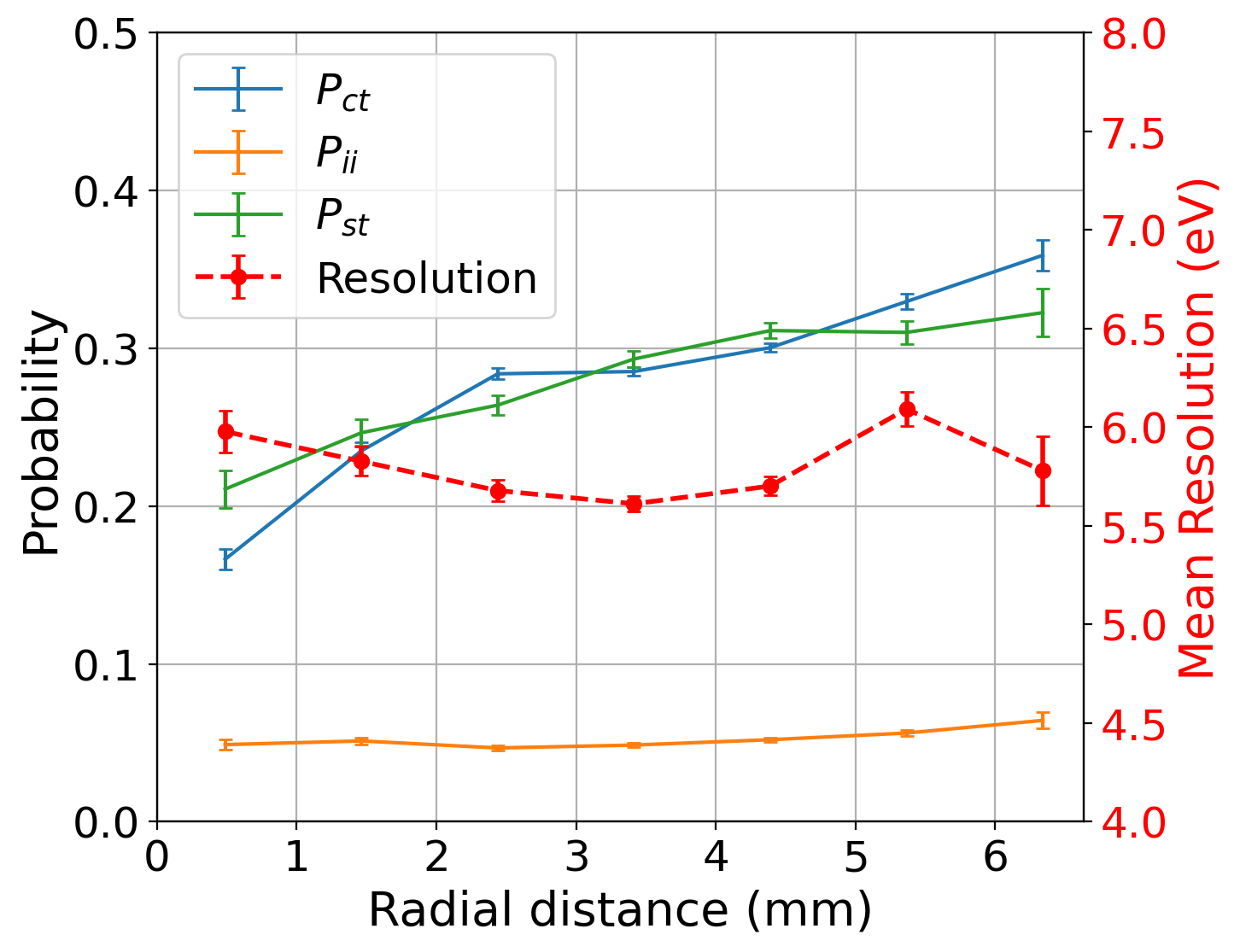}
    \includegraphics[width=0.32\linewidth]{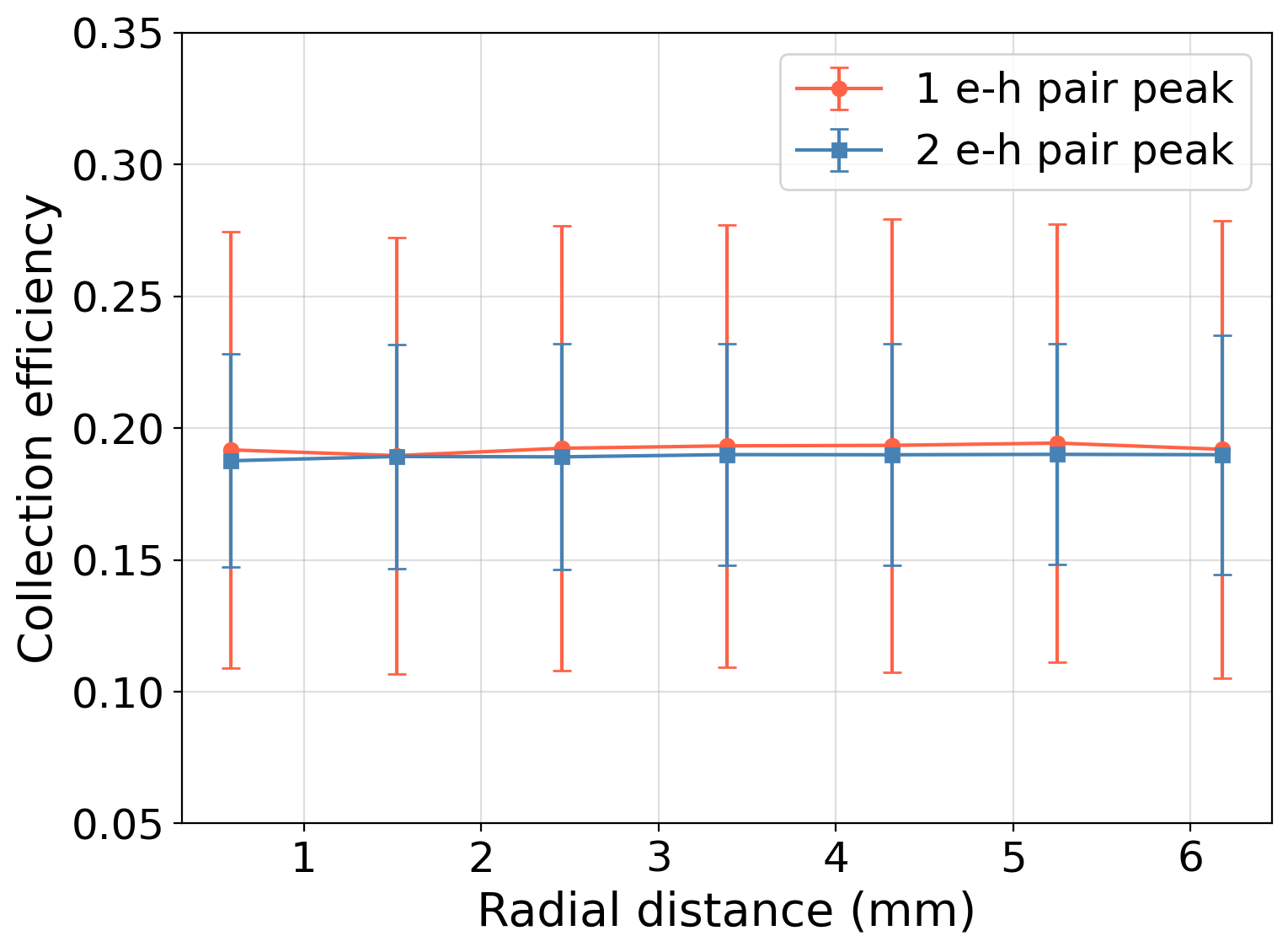}
    \caption{(\textbf{Left}) Sum of measured channel amplitudes for all direct-hit LED photons, for an HVeV detector bias of 100~V. The red curve is a fit to the data using a model that takes into account charge trapping and impact ionization (CTII) effects. The quantized peaks are direct evidence of the single-electron energy resolving capability of HVeV detectors. (\textbf{Middle}) Fitted energy resolution (red), bulk charge trapping (blue), surface charge trapping (green) and impact ionization (orange) probabilities as a function of radial distance with respect to the center of the detector. (\textbf{Right}) Phonon collection efficiency as a function of radial distance with respect to the center of the detector. Energy resolution is calculated from the response model described in Sec.~\ref{sec:det_resp}.} 
    %\nk{This might be more understandable as a single 1D plot showing mean value vs x, y, or radius. The main conclusions are that ST and II show no correlated and CT has a weak correlation, so the information density for presenting this way is low.} 
    
    \label{fig:ct_ii_probabilities}
\end{figure*}

\vspace{\baselineskip}

\textbf{2. Phonon collection efficiency vs. position}

Using the raw LED pulses, the total energy absorbed for each event was calculated and used to derive the phonon collection efficiency at each location. The phonon collection efficiency ($\epsilon$) describes the fraction of expected energy actually collected:
\begin{equation}
    \epsilon = \frac{E_{\rm abs}}{E_{n}} \times 100\%,
\end{equation}
where $E_{n}$ is the energy described by Eq. \ref{eq:Etot}, and $E_{\rm abs}$ is calculated by adding together the integrated pulse powers for a single event (coincident in the two channels), assuming it takes time $T$ for each trace to return to its baseline. More specifically,
\begin{equation}
\begin{split}
    E_{\rm abs} &= \sum_{ch} \int_0^T \Delta P dt \\ &= \sum_{ch} \int_0^T [(V_{\rm bias} - 2I_0R_L) \Delta I(t)- R_L(\Delta I(t))^2]dt
\end{split}
\label{eq:ce}
\end{equation}
where $I_0$ is the quiescent current flowing through the voltage-biased QET (TES) channels, $\Delta I$ is the change in QET (TES) current due to an event, $V_{\rm bias}$ is the QET (TES) bias voltage, and $R_L$ the sum of the parasitic and shunt resistance in the QET bias circuit \cite{kennard26}. %{\bf REFERENCE}. 

We then calculated the energy collection efficiency as a function of the radial distance $R$ from the detector center for measured events. The error bars were calculated from all the events at those positions within each  raidial bin. The results, shown in Fig.~\ref{fig:ct_ii_probabilities}, are consistent with uniform QET energy collection efficiency across the full detector surface. Our phonon collection efficiency averaged over all pixels of $\epsilon$ $ = 20 \pm 6\%$. Though smaller than our previously reported results ~\cite{kennard26} for this detector with $\epsilon$ $ = 61 \pm 20\%$ for SLAC, this measurement is consistent to within experimental uncertainties resulting from a largely fluctuating noise environment. We attribute the lower measured phonon collection efficiency to increased parasitic loads, which reduce the $V_{\rm bias}$ entering Eq.~\ref{eq:ce}. % The degraded energy resolution relative to Ref.~\cite{kennard26} reported in the previous section supports this interpretation.

\section{Position reconstruction}\label{sec:position} 
%\adp{Aditi}
As discussed in the introduction, understanding the position of an event is an extremely useful tool in low background physics searches. Typically, a single selection cut on reconstructed quantities that correlate with position is used to distinguish between ``surface'' and ``bulk'' events. The effective fiducial mass (and passage fraction as a function of energy) can then be estimated using the observed reduction for known bulk events. %This will of course require precise knowledge of these bulk events in advance. \\
In addition, the use of machine learning (ML) techniques can allow us to reconstruct event-by-event positions to enable more precise tailoring of cuts by defining an explicit radius and thus fiducial volume. This method, however, requires realistic training data with truth information to develop.

Utilizing the MEMS-based calibration system described in this paper strengthens both of these techniques. Rather than relying on low background (and thus low statistics) data to develop analytic cuts on reconstructed quantities, a MEMS-based data set provides a high statistics scan of a full detector surface that allows an analyzer to map trends to explicit positions. This removes the dependence on knowledge of bulk events to understand cut efficiencies, and also allows for greater tailoring and design of particular cuts given the truth information available. Similarly, this truth information makes this a robust dataset to train ML algorithms on.

Next, we present HVeV position reconstruction algorithms developed by examining MEMS datasets taken at different NFC detector bias voltages.

\subsection{Analytical Reconstruction}

\begin{figure*}
    \centering
    \includegraphics[width=0.31\linewidth]{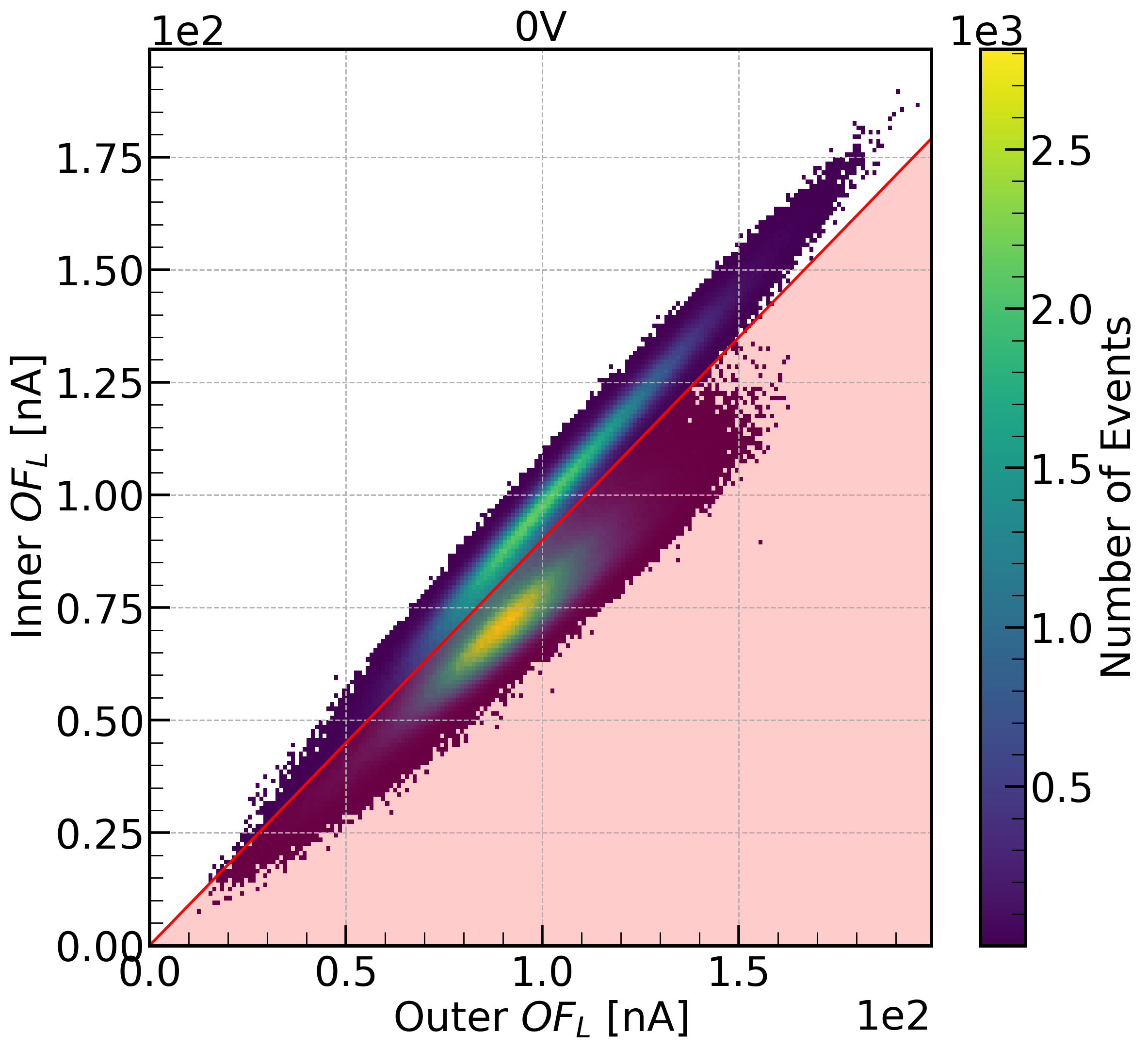}
    \includegraphics[width=0.3\linewidth]{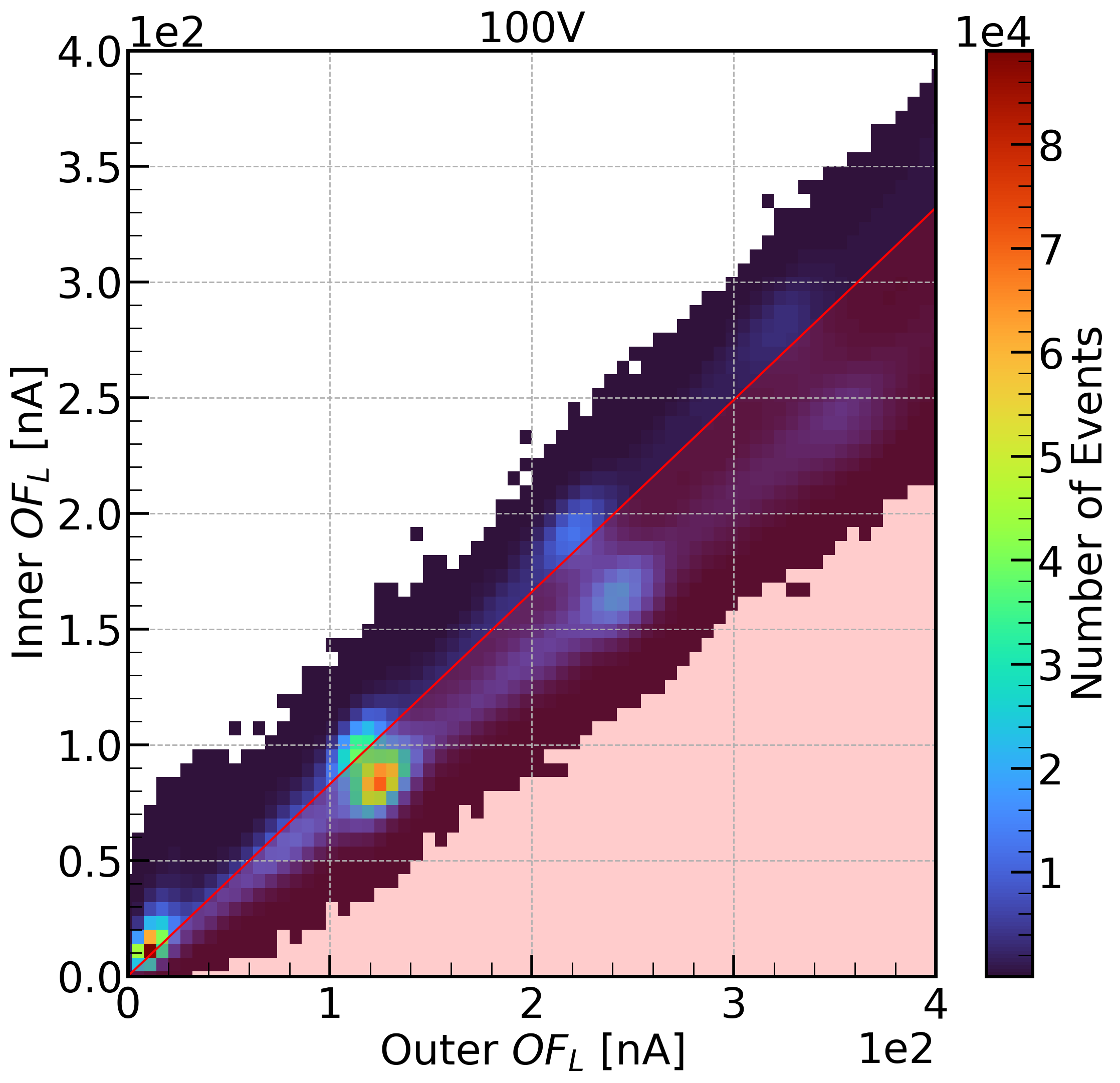}
    \includegraphics[width=0.3\linewidth]{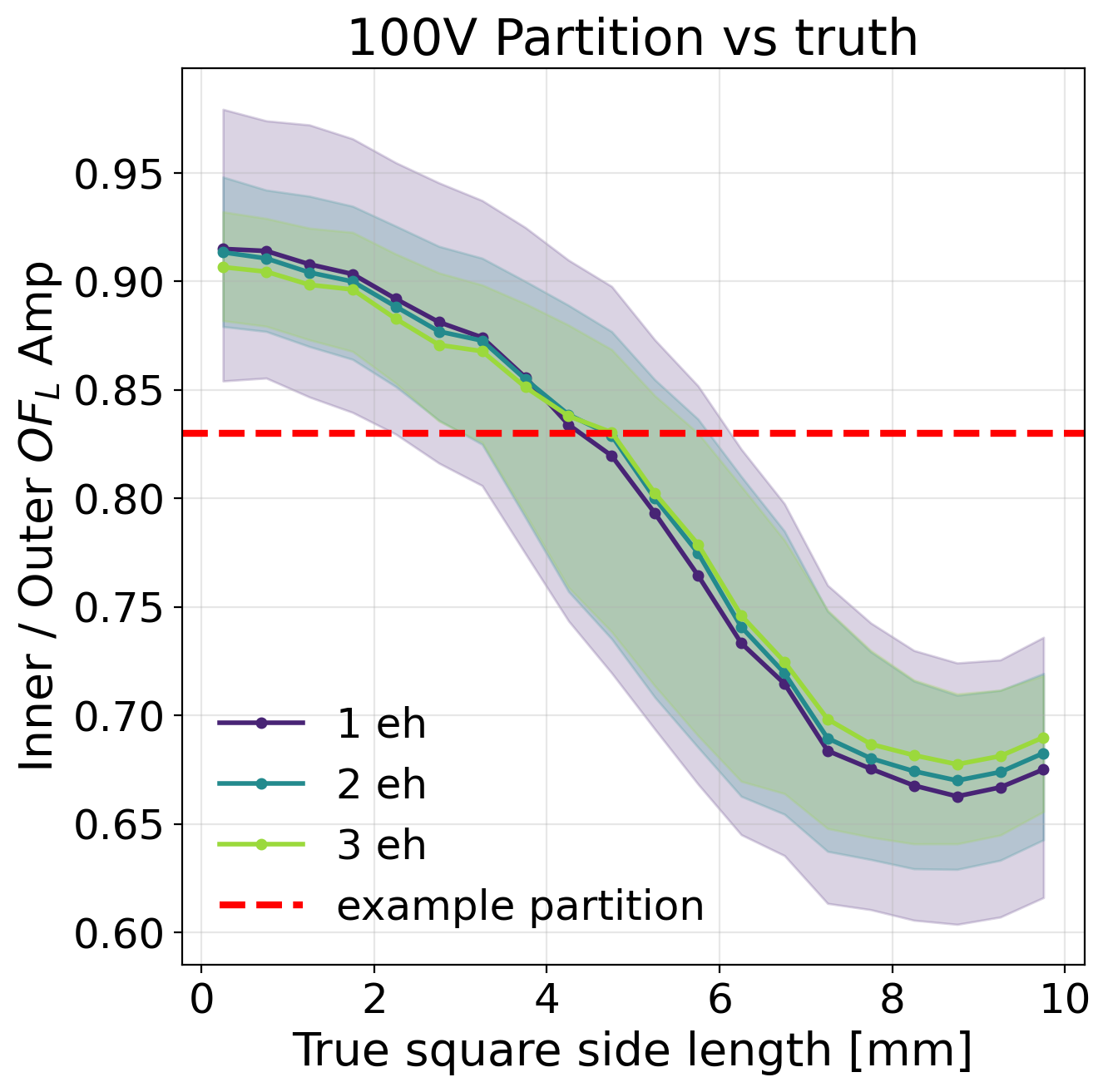}
    \caption{An example showing the definition of a partition-based position cut. \textbf{Left}: Cut on inner vs. outer amplitude for 0~V data. Events in the red highlighted region are removed as ``outer'', high radial events. \textbf{Middle}: Energy partition between two channels in 100~V data. \textbf{Right}: Average traditional cut (inner/outer amplitude) value as a function of square side length (centered on (0,0)) from different e$^-$/h$^+$ peaks. Shaded areas correspond to the per-event one-sigma percentiles within the bin.}% \nk{This is a main result, it should be full width. We need truth plots showing partition vs truth colored by energy or something as well to connect to next figure - this shows that past partition trends do correlate with position.}}} \hf{More on the right: This is the partition vs truth plot requested by Noah and the same things as plot \ref{fig:cut_v_len}. }
    \label{fig:trad_cut}
\end{figure*}

The cut efficiency is an important systematic uncertainty in dark matter analyses and is typically modeled through simulations with known partition labels. 
%Because dark matter search data obtained with this general type of detector is typically processed and reconstructed in the same way as the LED calibration data described in this paper, analytic cuts defined could theoretically be constructed without a MEMS calibration system. 
Traditional fiducialization methods, such as that illustrated in Fig.~\ref{fig:trad_cut}, define a partition cut based on the distribution of events in the optimal filter amplitude (OFL\_A) plane of the inner versus outer channels.  The strength of the technique that we demonstrate here, using a MEMS-based calibration system, lies not just in the design of a fiducial cut, but in the ability to accurately assess and reduce the systematic uncertainty associated with its performance by providing real position-labeled data. Additionally, longer, well-calibrated and labeled data sets can allow us to explore and design multiple cuts that otherwise might not be considered, given the lower statistics of a science data set. Below, we define a series of possible fiducial volume cuts after applying the data quality cuts discussed in Appendix \ref{sec:data_sel}. The performance of these cuts are compared to each other and to the ML method in Sec. \ref{sec:results}.

At its simplest, the detector readout gives four pieces of information for each event, the signal amplitude and phonon arrival time in each of the two channels. We construct three position cuts from combinations of these quantities, summarized in Table \ref{tab:detailed_analytic_cut_summary}. Henceforth, we refer to these cuts as ``analytic cuts" to distinguish them from the ML-based cuts derived later in the paper. These three cuts are compared with each other in Appendix~\ref{app:analytic_cuts}. Among the cuts defined in Table~\ref{tab:detailed_analytic_cut_summary}, we find that the Diff vs. Sum cut performs the best, and so use this as the benchmark to compare with ML methods and assess for energy dependence in Sec.~\ref{sec:results}.

%\begin{table}[!h]
%\caption{Analytic cuts investigated in this paper. Specific detail about the cut parameter can be found in Appendix \ref{app:analytic_cuts}.}
%\label{tab:analytic_cut_summary}
%\centering
%\begin{tabular}{|l|l|}
%\textbf{Cut name }      & \textbf{Position-dependent parameters}                                     \\ \hline
%Diff           & OFL\_diff                                             \\
%Diff vs Sum    & OFL\_sum, OFL\_diff                    \\
%Inner vs Outer & OFL\_A\_inner / OLF\_A\_outer   \\
%dt             & OFL\_t\_inner, OLF\_t\_outer
%\end{tabular}
%\end{table}

\begin{table}[!h]
\caption{Analytic cuts investigated in this paper. $B$ is the parameter that would be set to define a specific cut. Specific detail about the cut parameter can be found in Appendix \ref{app:analytic_cuts}.\\}

\label{tab:detailed_analytic_cut_summary}
\centering
\begin{tabular}{|c|c|}
\hline
\textbf{Cut name }      & \textbf{Cut }                                     \\ \hline
%Diff           & OFL\_A\_inner $>B +$ OLF\_A\_outer                                            \\
Diff vs. Sum    & OFL\_sum $>\frac{1}{B}$OFL\_diff + min(OFL\_sum)                     \\
Inner vs. Outer & OFL\_A\_inner $>B \times$OLF\_A\_outer   \\
dt             & OFL\_t\_inner $>B +$ OLF\_t\_outer\\
\hline
\end{tabular}
\end{table}
%\hf{Took out diff cut here, also we still need to get that analytic exploration appendix? Maybe just move some of the words here about why dt is not good etc into that appendix?}
% The mean value per radial bin for each of these cut parameters (see Appendix~\ref{app:analytic_cuts}) shows a very strong positional dependence and thus are good candidates for position cuts. The only noted exception to that is the cut based on time delay dt. While this cut may be able to differentiate between extreme outer vs extreme inner events, it is unlikely to have the `tune-ability' that the other cuts have for the in-between events  (see Appendix~\ref{apdx:results explanation}). We include it here for completeness to demonstrate that assessments done with MEMS are not limited only to amplitude information. 

The presence of calibration features at multiple energies in our region of interest allows us to also examine the event passage fraction of these cuts as a function of energy along with position. For HV data from the NFC detector where single e$^-$/h$^+$ pair peaks are visible (see Fig. \ref{fig:ct_ii_probabilities}), the energy dependence of the passage fraction of the cuts can be assessed by examining the passage fraction for events identified as from each peak.  %A similar study could be done for 0V data by using LEDs of multiple wavelengths.
Thus, by treating fiducial cut optimization as a two dimensional problem defined in energy and position, one can effectively enhance signal acceptance efficiency against surface background rejection.

%\mz{To be included: HV cuts, and energy dependence}
%\hf{For HV diff doesn't really make sense, will do the other ones}
%mz{My vote then is we just get rid of the diff cut, unless we want to include a discussion about how it doesn't work for the HV in the appendices} \hf{Yeah I agree, this is also the same as diff/sum assuming the total is constant across the board}

\subsection{ML reconstruction}
\label{subsec:ml_reconstruction}

The analytical fiducial cuts described in the previous section
were constructed from individual reconstructed quantities or
simple combinations thereof. However, the relationship between
event position and the measured detector observables is
generally nonlinear, and different observables may contain
complementary position information. Machine learning
provides a means of combining these observables to construct
a more flexible position estimator.

The MEMS-based calibration system is particularly
well suited for supervised ML reconstruction, as it provides
a large sample of detector events with known illumination
positions. These positions serve as ground-truth labels,
allowing the model to learn the relationship between the
measured detector response and the event location.

Using calibration data, we trained a fully connected
neural network to reconstruct the radial position of
individual events. The model inputs include the OF amplitudes, time delays, and baseline currents measured
in the inner and outer phonon channels. Motivated by the
approximate radial symmetry of the detector channel geometry,
the reconstruction was formulated as a one-dimensional
regression problem, with the radial distance from the detector
center as the training target. The network output gave the
reconstructed radius, $r_{\mathrm{pred}}$.

To account for variations in detector response with applied
bias voltage, we implemented a parameterized neural network
in which the detector bias voltage was included as an
additional input. This enables a single model to learn
position-dependent features across multiple operating
conditions. Further details of the network architecture,
training procedure, and validation are provided in
Appendix~\ref{app:ml_reconstruction}.

\begin{figure}[htbp]
    \centering
    \includegraphics[width=0.8\linewidth]{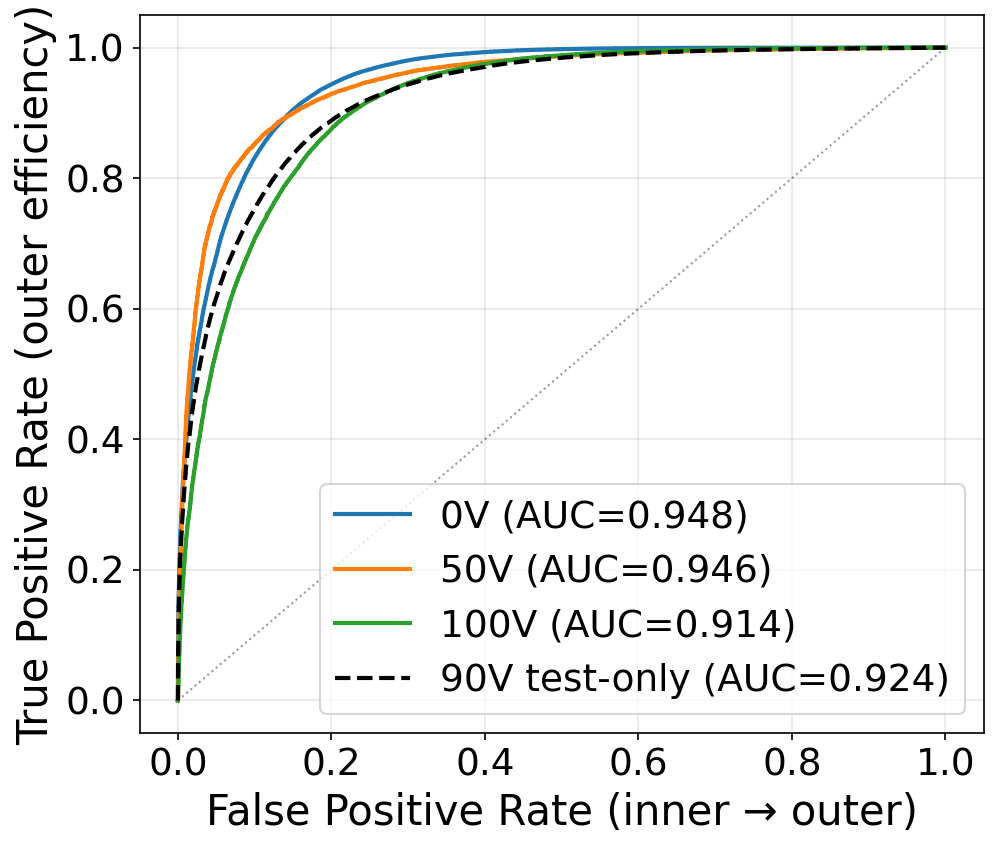}

\caption{Receiver operating characteristic (ROC)
curves for ML-based position reconstruction at detector
bias voltages of 0, 50, 90, and 100~V. The ground-truth
inner and outer event classes are defined by the
physical boundary between the inner and outer phonon
collection channels of the detector. The true
positive rate represents the fraction of inner-region
events retained, while the false positive rate represents
the fraction of outer-region events incorrectly accepted.
The 90~V dataset (black dashed curve) was excluded from
training and was used to evaluate the model's ability
to generalize to an unseen operating voltage.}

    \label{fig:ml_roc_voltage}
\end{figure}

The performance of the ML-based position reconstruction
was evaluated using receiver operating characteristic
(ROC) curves, as shown in Fig.~\ref{fig:ml_roc_voltage}.
For this comparison, the ground-truth event classes
were defined using the physical boundary between the
inner and outer phonon collection channels of the detector. Events were labeled as inner or outer according 
to their known MEMS illumination positions relative to
this boundary. The ROC curves were constructed by varying
the selection threshold on the reconstructed radius,
$r_{\mathrm{pred}}$. The true positive rate (TPR)
represents the fraction of events originating within
the inner-channel region that are retained, while the
false positive rate (FPR) represents the fraction of
events originating within the outer-channel region
that are incorrectly accepted.

This fixed physical boundary provided a common reference
for evaluating the reconstruction performance across
different detector operating voltages. In addition,
we investigated the performance for different square
fiducial regions by varying their side lengths, as
described in Appendix~\ref{app:ml_reconstruction}.

The model was evaluated using datasets collected at four
detector bias voltages: 0~V, 50~V, 90~V, and 100~V.
While the 0~V, 50~V, and 100~V datasets were used for
training, the 90~V dataset was reserved for independent
evaluation. The ROC performance at 90~V is comparable
to that obtained at the training voltages, demonstrating
that the parameterized network can interpolate between
operating conditions not explicitly included in training.
The somewhat degraded performance at 100~V is consistent
with the higher noise level and observed baseline shifts
in that dataset.

The ML-based position estimator can also be used to define
fiducial selections by varying the threshold on the
reconstructed radius. Using the known MEMS illumination
positions, we evaluated the resulting bulk acceptance and
surface rejection efficiencies for different fiducial
regions. These efficiencies are compared with those obtained
using the analytical cuts in Sec.~\ref{sec:results}, providing
a quantitative assessment of their relative performance
for fiducial volume selection.

%\section{Position dependence of detector properties}

%\subsection{High voltage response}
% \subsection{Noise}

%\begin{figure}
%    \centering
%    \includegraphics[width=3in]{figs/100V pass fraction channel boundary.png}
%    \caption{}
%    \label{fig:pass_rate_ratio_cut}
%\end{figure}

%\begin{figure}
%    \centering
%    \includegraphics[width=3in]{figs/position_reco2.png}
%    \caption{Position reconstruction, in terms of passage fraction, for different amplitudes. \hf{We can keep this if we use ROCs but same info in the surface rejection or bulk acceptance plots}}
%    \label{fig:placeholder}
%\end{figure}

%\begin{figure}
%    \centering
%    \includegraphics[width=3in]{figs/100V ML vs analytical cut efficiencies.png}
%    \caption{Position reconstruction, in terms of passage fraction, comparison bt ML and analytical cuts.\hf{Yeah this is a repeat of the info below}}
%    \label{fig:efficiency-comparison}
%\end{figure}

%\begin{figure}
%    \centering
%    \includegraphics[width=3in]{figs/ROC_comparison.png}
%    \caption{\textbf{PLACEHOLDER, need to be updated. Also the fiducial area here is a circle} True and false pass rates for various circular fiducial volumes}
%    \label{fig:ROC-comparison}
%\end{figure}

\section{Results and discussion}\label{sec:results}

By applying the MEMS-based calibration system to scan the surface of a SuperCDMS HVeV detector, we demonstrate its utility along two principal directions: (1) characterizing the spatial uniformity of key detector performance metrics, including energy resolution, phonon collection efficiency, and charge transport probabilities, and (2) enabling position reconstruction of energy deposits from particle interactions, with direct implications for fiducial volume definition and background rejection.

%Section~\ref{sec:det_resp}, 

In Fig.~\ref{fig:ct_ii_probabilities} we showed that %the spatial information provided by the MEMS calibration system allows us to derive relative channel weights that equalize intrinsic channel response, yielding unbiased energy reconstruction with improved resolution. We further demonstrated 
%that detector energy resolution and phonon collection efficiency are spatially uniform 
%XXXXXXXXXXXXXX
the charge trapping probabilities are enhanced at large radii. These effects are likely due to microscopic damage introduced during wafer dicing.  %Observed localized non-uniformities in the charge trapping probability near the detector center, is attributed to an instrumental artifact of the MEMS optical system.
In addition, we defined analytical cut parameters derived from individual reconstructed quantities and a machine-learning-based approach that optimally combines multiple available reconstructed observables in Sec.~\ref{sec:position}. We compare and assess the cuts defined in this paper by computing the following three metrics as a function of cut threshold and energy:
\begin{enumerate}
    \item \textbf{Total passage fraction}: the percentage of events that pass the cut at each pixel, integrated over the surface of the chip. This will be the total number of events that would pass the cut for uniformly distributed energy deposition.
    \item \textbf{Surface rejection efficiency}: for each cut value, we calculate the total passage fraction and interpret it as an effective volume, and associate it with some bulk area in the detector based on this. So a cut that results in a total passage fraction of 30\% would be associated with a square (given the geometry of the HVeV chip) centered on (0,0) that spans 30\% of the total area of the chip. The ``surface rejection efficiency'' is defined as the fraction of events outside of this region that do not pass the cut. 
%A poor surface rejection efficiency suggests that the cut does not define a particular area very well. 
    \item \textbf{Bulk acceptance efficiency}: as the counterpart of surface rejection efficiency, bulk acceptance efficiency is defined as the fraction of events inside the fiducial region that pass the cut.
\end{enumerate}
The bulk acceptance efficiency defined above is mathematically equal to the true positive rate, while the surface rejection efficiency represents a true negative rate (see Appendix \ref{app:ml_reconstruction}). %The representation adopted here allows one to explicitly determine the performance at a particular position on the detector. 
The ability to define fiducial cuts as a function of position is critical in our ability to distinguish surface and edge backgrounds with characteristic spatial distributions when performing a dark matter search. The modified representation adopted here, in terms of bulk acceptance and surface rejection rather than a standard ROC curve, makes this position dependence explicitly transparent.
 
\begin{figure*}
    \centering
    \includegraphics[width=\linewidth]{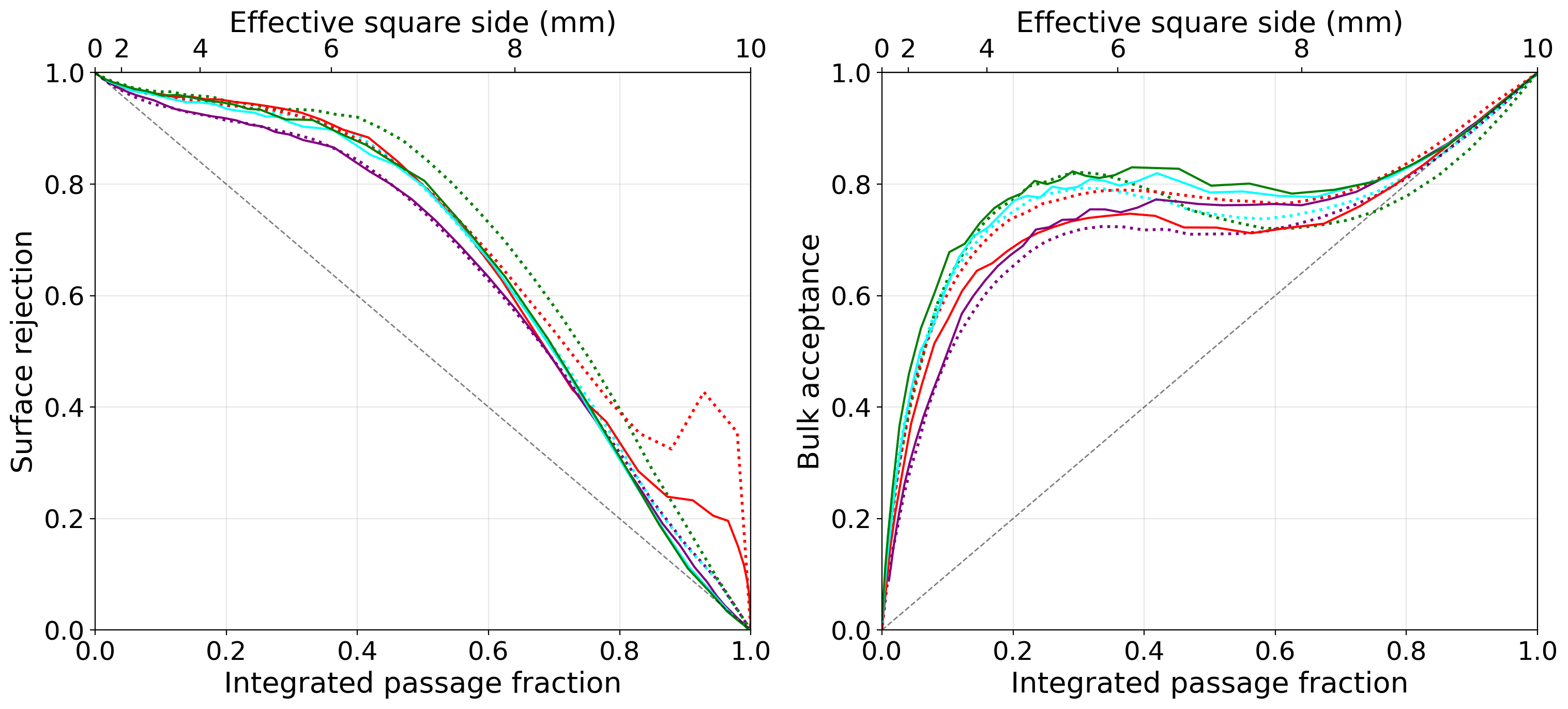}
    \caption{Surface rejection (\textbf{left}) and bulk acceptance (\textbf{right}) as a function of integrated passage fraction and effective square side length for 0 V (\textbf{red}), 1 e$^-$/h$^+$ peak at 100 V (\textbf{purple}),  2e$^-$/h$^+$ peak at 100 V (\textbf{cyan}) and  3e$^-$/h$^+$ peak at 100 V (\textbf{green}). The solid vs. dotted lines show the best performing analytical cut vs. machine learning cut, respectively. The grey dotted line is shown for reference and corresponds to randomly selecting events.}
    \label{fig:in_out_ML_all}
\end{figure*}

For each of the cuts described in Sec. \ref{sec:position}, we evaluate these two metrics as a function of the cut parameter. Figure~\ref{fig:in_out_ML_all} plots the surface rejection efficiency and bulk acceptance efficiency as a function of the integrated passage fraction, with the `effective square side length' used as an additional axis to facilitate easier visualization of the integrated passage fraction. For the analytic cut, we compare the best performing cut, Diff vs. Sum, for which the cut parameter is defined in Table~\ref{tab:detailed_analytic_cut_summary}. For the ML-based cut, the cut parameter is represented by a square side-length, consistent with the chip and mask geometry of the device. Tuning the cut parameter defines the inner volume we want to accept as our ``bulk''. See Appendix \ref{apdx:results explanation} for a comparison to other cuts defined in Table~\ref{tab:detailed_analytic_cut_summary}.

For the specific device investigated in this work, the ML-based fiducial cut demonstrates enhanced bulk acceptance and surface rejection efficiency, the latter mostly near the detector edges, compared to the analytically derived methods in the 0~V data. It also achieves superior surface rejection efficiency when the signal-to-noise ratio is high, as is the case for the higher quantized charge peaks. This improvement is likely driven by the ML model's capacity to exploit correlations across multiple reconstructed quantities which is most effective under stable, high signal-to-noise conditions but can be compromised by non-stationary noise contributions. Both the analytical and ML-based methods converge toward the reference line representing random classification where the ability to distinguish position is lost. This is driven by the cut boundary approaching the non-instrumented regions along the detector edge. Notably, the ML-based method maintains better surface rejection efficiency near the detector edges compared to the analytical approaches.

In the high-voltage data, the ML-based method exhibits slightly degraded performance relative to the analytical cuts, suggesting increased sensitivity to the observed deterioration in detector response under HV operation. This behavior is further illustrated in Fig.~\ref{fig:in_out_ML_all}, where the ML-based selection shows reduced bulk acceptance and surface rejection for the full 100~V dataset. We attribute this to a shift in detector operating conditions during data collection where the model was trained exclusively on the initial 100~V data, acquired prior to the onset of the baseline drift and substantial HV performance degradation documented in Appendix~\ref{app:HV_decay} (see Fig.~\ref{fig:HV-fits}), but was evaluated on the complete 100~V dataset, including events recorded after these changes. The resulting train-test distribution mismatch compromises the model's discriminating power in the post-degradation data. Retraining or adapting the model to account for evolving operating conditions is expected to recover performance and is left to future work. We also note that the cut performance generally improves with energy in the HV data, partly driven by improvements in the resolution of reconstructed quantities at higher energies resulting from larger signal-to-noise ratios.

Cut selection and in particular cut parameter optimization based on expected signal and background distribution for a particular dataset can be derived from plots like Fig.~\ref{fig:in_out_ML_all}. With the position-resolved metrics presented here, cut optimization can be achieved by maximizing the total bulk acceptance efficiency and surface rejection efficiency, thereby achieving the best signal-to-background ratio for surface and side distributed background events. For example, where the spatial distribution of a background is known, the fractional volume it occupies defines a natural operating point for cut optimization. The optimal fiducial cut is the one that maximizes the surface rejection efficiency when the excluded detector volume corresponds to the spatial extent of that background. In practice, this amounts to reading off the surface rejection at the fractional volume on the x-axis of Fig.~\ref{fig:in_out_ML_all} that matches the region where the background is known to reside, and selecting the cut with the highest surface rejection at that point.

 For example, consider the inner vs. outer cut. In the absence of the MEMS-based calibration system used in this paper, the partition cut is conventionally placed to separate the two distinct populations in Fig. \ref{fig:trad_cut}, retaining events with a larger inner channel amplitude. From the right panel in Fig.~\ref{fig:trad_cut}, this ends up corresponding to a cut parameter of $\sim$ 0.83, giving a square side length of 4 mm and an integrated passage fraction of $\sim$20\% of the total area. Beyond this cut value, the number of events localized in the inner channel and thus registering a larger inner channel amplitude, decreases rapidly towards the detector edge, offering very little gain from retaining them.

The MEMS-based calibration system enables us to add more degrees of freedom to this cut optimization process. For the cuts developed in this work, Fig. \ref{fig:in_out_ML_all} shows that both the bulk acceptance and surface rejection efficiency stay approximately constant out to integrated passage fractions of $\sim$50\% ($\sim$ 7 mm square side length or $\sim$50\% of the total area). This implies that for edge-localized backgrounds, all the cuts derived from the MEMS-method achieve comparable rejection efficiency for approximately the same cut parameter. Thus, in this example, by capturing the position dependence of the signal-to-background ratio the MEMS-informed cuts enable a significantly more permissive fiducial selection without sacrificing background rejection, increasing the effective dark matter search exposure by a factor of $\sim$2.5 relative to the conventional approach.

In this work, we thus present not only a framework for deriving position-based fiducial cuts, but also a methodology for optimizing the chosen cut to maximize search exposure for a given dataset. Beyond fiducialization, the ability to benchmark spatial uniformity of the detector response also enables post-fabrication characterization of next-generation dark matter detectors.

Together, these capabilities constitute a cohesive, multi-purpose calibration tool and analysis methodology. By applying the position-resolved calibration technique developed here, spatially localized backgrounds (such as the Low Energy Excess) can potentially be identified and addressed in two complementary ways: (1) through optimized fiducial cuts that efficiently reject them in current devices, and (2) through spatial characterization that directly informs the design of next-generation detectors for low-mass dark matter searches.

\section*{Acknowledgements}
\label{sec:acknowledgement}

The work presented in this paper was supported by the Department of Energy, Laboratory Directed Research and Development program at SLAC National Accelerator Laboratory, under contract DE-AC02-76SF00515 and as part of the Panofsky Fellowship awarded to Kelly Stifter. The authors would like to thank the SuperCDMS collaboration for providing the DCRCs, SQUIDs and data acquisition software used in this work. The detector was fabricated at Texas A\&M university with support provided by the Mitchel Institute. Caitlyn Stone-Whitehead and Kyle Kennard were supported by the US Department of Energy Graduate Student Research Program (SCGSR). The SCGSR program is administered by the Oak Ridge Institute for Science and Education (ORISE) for the DOE. ORISE is managed by ORAU under contract number DESC0014664. All opinions expressed in this paper are the author’s and do not necessarily reflect the policies and views of DOE, ORAU, or ORISE. The authors also acknowledge the support of the Natural Sciences and Engineering Research Council of Canada and the Arthur B. McDonald Canadian Astroparticle Physics Research Institute.

\bibliographystyle{unsrtnat}
\bibliography{paper}% Produces the bibliography via BibTeX.

\begin{thebibliography}{41}
\providecommand{\natexlab}[1]{#1}
\providecommand{\url}[1]{\texttt{#1}}
\expandafter\ifx\csname urlstyle\endcsname\relax
  \providecommand{\doi}[1]{doi: #1}\else
  \providecommand{\doi}{doi: \begingroup \urlstyle{rm}\Url}\fi

\bibitem[Kennard et~al.(2026)Kennard, Pradeep, Buchanan, et~al.]{kennard26}
Kyle Kennard, Aditi Pradeep, Mason Buchanan, et~al.
\newblock Performance of a supercdms hvev detector with sub-ev energy resolution and single charge-sensitivity.
\newblock \emph{Nucl. Instrum. Methods Phys. Res. A}, 1091:\penalty0 171753, 2026.
\newblock ISSN 0168-9002.
\newblock \doi{10.1016/j.nima.2026.171753}.

\bibitem[Ren et~al.(2021)Ren, Bathurst, Chang, et~al.]{ren21}
R.~Ren, C.~Bathurst, Y.~Y. Chang, et~al.
\newblock Design and characterization of a phonon-mediated cryogenic particle detector with an ev-scale threshold and 100 kev-scale dynamic range.
\newblock \emph{Phys. Rev. D}, 104:\penalty0 032010, Aug 2021.
\newblock \doi{10.1103/PhysRevD.104.032010}.

\bibitem[Bui et~al.(2025)Bui, Chang, Chang, , et~al.]{bui2025}
T.~K. Bui, C.~L. Chang, Y.-Y. Chang, , et~al.
\newblock First limits on light dark matter interactions in a low threshold two-channel athermal phonon detector from the tesseract collaboration.
\newblock \emph{Phys. Rev. Lett.}, 135:\penalty0 161002, Oct 2025.
\newblock \doi{10.1103/hsrl-crvf}.

\bibitem[Anthony-Petersen et~al.(2024{\natexlab{a}})Anthony-Petersen, Biekert, Chang, et~al.]{anthonypeterson2024}
R.~Anthony-Petersen, A.~Biekert, C.~L. Chang, et~al.
\newblock Demonstration of the herald superfluid helium detector concept.
\newblock \emph{Phys. Rev. D}, 110:\penalty0 072006, Oct 2024{\natexlab{a}}.
\newblock \doi{10.1103/PhysRevD.110.072006}.

\bibitem[Barak et~al.(2020)Barak, Bloch, Cababie, et~al.]{Barak_2020}
Liron Barak, Itay~M. Bloch, Mariano Cababie, et~al.
\newblock {SENSEI: Direct-Detection Results on sub-GeV Dark Matter from a New Skipper-CCD}.
\newblock \emph{Phys. Rev. Lett.}, 125\penalty0 (17):\penalty0 171802, 2020.
\newblock \doi{10.1103/PhysRevLett.125.171802}.

\bibitem[Abbamonte et~al.(2025)Abbamonte, Albert, Alves, et~al.]{splendor2025}
P.~Abbamonte, A.~Albert, D.~S.~M. Alves, et~al.
\newblock Splendor: a novel detector platform to search for light dark matter with narrow-gap semiconductors, 2025.

\bibitem[Griffin et~al.(2021)Griffin, Hochberg, Inzani, et~al.]{Griffin_2021}
Sin\'ead~M. Griffin, Yonit Hochberg, Katherine Inzani, et~al.
\newblock {Silicon carbide detectors for sub-GeV dark matter}.
\newblock \emph{Phys. Rev. D}, 103\penalty0 (7):\penalty0 075002, 2021.
\newblock \doi{10.1103/PhysRevD.103.075002}.

\bibitem[Hochberg et~al.(2016)Hochberg, Zhao, and Zurek]{Hochberg_2016}
Yonit Hochberg, Yue Zhao, and Kathryn~M. Zurek.
\newblock {Superconducting Detectors for Superlight Dark Matter}.
\newblock \emph{Phys. Rev. Lett.}, 116\penalty0 (1):\penalty0 011301, 2016.
\newblock \doi{10.1103/PhysRevLett.116.011301}.

\bibitem[Albakry et~al.(2027)Albakry, Alkhatib, Alonso-Gonz\'alez, et~al.]{ALBAKRY2027103293}
M.F. Albakry, I.~Alkhatib, D.~Alonso-Gonz\'alez, et~al.
\newblock Calibration and performance of germanium high voltage detectors for supercdms snolab.
\newblock \emph{Astropart. Phys}, 184:\penalty0 103293, 2027.
\newblock ISSN 0927-6505.
\newblock \doi{10.1016/j.astropartphys.2026.103293}.

\bibitem[Albakry et~al.(2025{\natexlab{a}})Albakry, Alkhatib, Alonso-Gonz\'alez, et~al.]{PhysRevD.111.012006}
M.~F. Albakry, I.~Alkhatib, D.~Alonso-Gonz\'alez, et~al.
\newblock Light dark matter constraints from supercdms hvev detectors operated underground with an anticoincidence event selection.
\newblock \emph{Phys. Rev. D}, 111:\penalty0 012006, Jan 2025{\natexlab{a}}.
\newblock \doi{10.1103/PhysRevD.111.012006}.

\bibitem[Akerib et~al.(2026)Akerib, Musalhi, Alder, et~al.]{akerib2026measurementmuonfluxsanford}
D.~S. Akerib, A.~K.~Al Musalhi, F.~Alder, et~al.
\newblock Measurement of the muon flux at the sanford underground research facility with the lux-zeplin dark matter detector, 2026.

\bibitem[Akerib et~al.(2017)Akerib, Akerlof, Akimov, et~al.]{AKERIB20171}
D.S. Akerib, C.W. Akerlof, D.~Yu Akimov, et~al.
\newblock Identification of radiopure titanium for the lz dark matter experiment and future rare event searches.
\newblock \emph{Astropart. Phys}, 96:\penalty0 1--10, 2017.
\newblock ISSN 0927-6505.
\newblock \doi{https://doi.org/10.1016/j.astropartphys.2017.09.002}.

\bibitem[Alloni et~al.(2025)Alloni, Benato, Carniti, et~al.]{resnova2025}
D.~Alloni, G.~Benato, P.~Carniti, et~al.
\newblock New dark matter direct search based on archaeological pb.
\newblock \emph{Phys. Rev. D}, 111:\penalty0 103050, May 2025.
\newblock \doi{10.1103/wcvd-rk1f}.

\bibitem[Baxter et~al.(2025)Baxter, Essig, Hochberg, et~al.]{baxter2025}
D.~Baxter, R.~Essig, Y~Hochberg, et~al.
\newblock Low-energy backgrounds in solid-state phonon and charge detectors.
\newblock \emph{Annual Review of Nuclear and Particle Science}, 75:\penalty0 301--326, 2025.
\newblock \doi{10.1146/annurev-nucl-121423-100849}.

\bibitem[Adari et~al.(2022)Adari, Aguilar-Arevalo, Amidei, et~al.]{Excess2022}
P.~Adari, A.~Aguilar-Arevalo, D.~Amidei, et~al.
\newblock Excess workshop: Descriptions of rising low-energy spectra.
\newblock \emph{SciPost Phys. Proc.}, page 001, 2022.
\newblock \doi{10.21468/SciPostPhysProc.9.001}.

\bibitem[Albakry et~al.(2022)Albakry, Alkhatib, Amaral, et~al.]{Albakry_2022}
M.F. Albakry, I.~Alkhatib, D.W.P. Amaral, et~al.
\newblock {Investigating the sources of low-energy events in a SuperCDMS-HVeV detector}.
\newblock \emph{Phys. Rev. D}, 105\penalty0 (11), 2022.
\newblock ISSN 2470-0029.
\newblock \doi{10.1103/physrevd.105.112006}.

\bibitem[Abele et~al.(2026)Abele, Angloher, Arnold, and et~al.]{nucleus2026}
H.~Abele, G.~Angloher, B.~Arnold, and et~al.
\newblock Characterization of the low energy excess using a nucleus al$_2$o$_3$ detector.
\newblock \emph{Eur. Phys. J. C}, 86:\penalty0 831, 2026.
\newblock \doi{10.1140/epjc/s10052-026-15950-3}.

\bibitem[Anthony-Petersen et~al.(2024{\natexlab{b}})Anthony-Petersen, Biekert, Bunker, and et~al.]{tesseract_2024}
R.~Anthony-Petersen, A.~Biekert, R.~Bunker, and et~al.
\newblock A stress-induced source of phonon bursts and quasiparticle poisoning.
\newblock \emph{Nat. Commun.}, 15:\penalty0 6444, 2024{\natexlab{b}}.
\newblock \doi{10.1038/s41467-024-50173-8}.

\bibitem[Stifter et~al.(2025)Stifter, Magoon, Anderson, and et. al.]{mems2025}
Kelly Stifter, Hannah Magoon, Adam~J. Anderson, and et. al.
\newblock {Cryogenic optical beam steering for superconducting device calibration}.
\newblock \emph{J. Opt. Microsyst.}, 5\penalty0 (2):\penalty0 024503, 2025.
\newblock \doi{10.1117/1.JOM.5.2.024503}.

\bibitem[Albakry et~al.(2026{\natexlab{a}})Albakry, Alkhatib, Alonso-Gonz{\'a}lez, and et. al.]{hvevdm2026}
M.~F. Albakry, I.~Alkhatib, D.~Alonso-Gonz{\'a}lez, and et. al.
\newblock Search for low-mass electron-recoil dark matter using a single-charge sensitive supercdms-hvev detector.
\newblock \emph{Phys. Rev. D}, 113:\penalty0 032001, Feb 2026{\natexlab{a}}.
\newblock \doi{10.1103/5lnp-6mng}.

\bibitem[Albakry et~al.(2025{\natexlab{b}})Albakry, Alkhatib, Alonso-Gonz{\'a}lez, and et. al.]{hvevdm2025}
M.~F. Albakry, I.~Alkhatib, D.~Alonso-Gonz{\'a}lez, and et. al.
\newblock Light dark matter constraints from supercdms hvev detectors operated underground with an anticoincidence event selection.
\newblock \emph{Phys. Rev. D}, 111:\penalty0 012006, Jan 2025{\natexlab{b}}.
\newblock \doi{10.1103/PhysRevD.111.012006}.

\bibitem[Neganov and Trofimov(1985)]{neganov1985}
B.~Neganov and V.~Trofimov.
\newblock Ussr patent no 1037771.
\newblock \emph{Otkrytia i izobreteniya}, 146:\penalty0 215, 1985.

\bibitem[Luke(1988)]{Luke1988}
P.~N. Luke.
\newblock Voltage-assisted calorimetric ionization detector.
\newblock \emph{Journal of Applied Physics}, 64:\penalty0 6858--6860, 1988.
\newblock \doi{10.1063/1.341976}.

\bibitem[Irwin et~al.(1995)Irwin, Nam, Cabrera, et~al.]{irwin95qet}
K.~D. Irwin, S.~W. Nam, B.~Cabrera, et~al.
\newblock A quasiparticle‐trap‐assisted transition‐edge sensor for phonon‐mediated particle detection.
\newblock \emph{Rev. Sci. Instrum.}, 66\penalty0 (11):\penalty0 5322--5326, 1995.
\newblock ISSN 0034-6748.
\newblock \doi{10.1063/1.1146105}.

\bibitem[Simchony et~al.(2024)Simchony, J.~Smith, Young, et~al.]{simchony24}
Aviv Simchony, Zoë J.~Smith, Betty Young, et~al.
\newblock Diamond and sic detectors for rare event searches.
\newblock \emph{J. Low Temp. Phys.}, 216:\penalty0 363--370, 2024.
\newblock \doi{10.1007/s10909-024-03148-4}.

\bibitem[Tabassum et~al.(2025)Tabassum, Aralis, Anczarski, et~al.]{tabassum25}
N.~Tabassum, T.~Aralis, J.~Anczarski, et~al.
\newblock Broadband optical modulation and control at millikelvin temperatures.
\newblock \emph{Rev. Sci. Instrum.}, 96\penalty0 (10):\penalty0 103101, 2025.
\newblock ISSN 0034-6748.
\newblock \doi{10.1063/5.0287214}.

\bibitem[Barends et~al.(2011)Barends, Wenner, Lenander, and et. al.]{barends2011}
R.~Barends, J.~Wenner, M.~Lenander, and et. al.
\newblock Minimizing quasiparticle generation from stray infrared light in superconducting quantum circuits.
\newblock \emph{Appl. Phys. Lett.}, 99:\penalty0 113507, 2011.
\newblock \doi{10.1063/1.3638063}.

\bibitem[Irwin(1995)]{irwin95etf}
K.~D. Irwin.
\newblock An application of electrothermal feedback for high resolution cryogenic particle detection.
\newblock \emph{Appl. Phys. Lett.}, 66\penalty0 (15):\penalty0 1998--2000, 1995.
\newblock ISSN 0003-6951.
\newblock \doi{10.1063/1.113674}.

\bibitem[Hansen et~al.(2010)Hansen, DeJongh, Hall, et~al.]{hansen10}
Sten Hansen, Fritz DeJongh, Jeter Hall, et~al.
\newblock The cryogenic dark matter search test stand warm electronics card.
\newblock In \emph{IEEE Nuclear Science Symposium \& Medical Imaging Conference}, pages 1392--1395, 2010.
\newblock \doi{10.1109/NSSMIC.2010.5874000}.

\bibitem[Bridson(2007)]{poissonsampling}
Robert Bridson.
\newblock Fast poisson disk sampling in arbitrary dimensions.
\newblock In \emph{SIGGRAPH '07: ACM SIGGRAPH 2007 sketches}, page~22. ACM, 2007.
\newblock \doi{10.1145/1278780.1278807}.

\bibitem[Albakry et~al.(2026{\natexlab{b}})Albakry, Alkhatib, Alonso-González, and et. al.]{NxM2026}
M.F. Albakry, I.~Alkhatib, D.~Alonso-González, and et. al.
\newblock Multi-channel, multi-template event reconstruction for supercdms data using machine learning.
\newblock \emph{Nucl. Instrum. Methods Phys. Res. A}, 1087:\penalty0 171437, 2026{\natexlab{b}}.
\newblock ISSN 0168-9002.
\newblock \doi{10.1016/j.nima.2026.171437}.

\bibitem[Kelsey et~al.(2023)Kelsey, Agnese, Alam, et~al.]{G4CMP}
M.H. Kelsey, R.~Agnese, Y.F. Alam, et~al.
\newblock G4cmp: Condensed matter physics simulation using the geant4 toolkit.
\newblock \emph{Nucl. Instrum. Methods Phys. Res. A}, 1055:\penalty0 168473, 2023.
\newblock ISSN 0168-9002.
\newblock \doi{https://doi.org/10.1016/j.nima.2023.168473}.

\bibitem[Kaplan(1979)]{KaplanAMM}
S.~Kaplan.
\newblock Acoustic matching of superconducting films to substrates.
\newblock \penalty0 (37), 1979-12-31 00:12:00 1979.

\bibitem[Kozorezov et~al.(2000)Kozorezov, Volkov, Wigmore, et~al.]{Kozorezov}
A.~G. Kozorezov, A.~F. Volkov, J.~K. Wigmore, et~al.
\newblock Quasiparticle-phonon downconversion in nonequilibrium superconductors.
\newblock \emph{Phys. Rev. B}, 61:\penalty0 11807--11819, 2000.
\newblock \doi{10.1103/PhysRevB.61.11807}.

\bibitem[Nagakubo et~al.(2020)Nagakubo, Lee, Ogi, Moriyama, and Ono]{10.1063/1.5131768}
A.~Nagakubo, H.~T. Lee, H.~Ogi, T.~Moriyama, and T.~Ono.
\newblock Elastic constants of beta tungsten thin films studied by picosecond ultrasonics and density functional theory.
\newblock \emph{Applied Physics Letters}, 116\penalty0 (2):\penalty0 021901, 01 2020.
\newblock ISSN 0003-6951.
\newblock \doi{10.1063/1.5131768}.
\newblock URL \url{https://doi.org/10.1063/1.5131768}.

\bibitem[Chen et~al.(2019)Chen, Ma, Wen, and Li]{Chen2019Tungsten}
Yani Chen, Jinlong Ma, Shihao Wen, and Wu~Li.
\newblock Body-centered-cubic structure and weak anharmonic phonon scattering in tungsten.
\newblock \emph{npj Computational Materials}, 5:\penalty0 98, 2019.
\newblock \doi{10.1038/s41524-019-0235-7}.
\newblock URL \url{https://doi.org/10.1038/s41524-019-0235-7}.

\bibitem[Neganov and Trofimov(1978)]{Neganov1978}
B~S Neganov and V~N Trofimov.
\newblock Possibility of producing a bulky supersensitive thermal detector at a temperature close to absolute zero.
\newblock \emph{JETP Lett. (USSR) (Engl. Transl.); (United States)}, 28:6, 1978.
\newblock ISSN ISSN JTPLA.
\newblock URL \url{https://www.osti.gov/biblio/6230258}.

\bibitem[Wilson et~al.(2024)Wilson, Zaytsev, von Krosigk, et~al.]{Wilson_2024}
M.J. Wilson, A.~Zaytsev, B.~von Krosigk, et~al.
\newblock Improved modeling of detector response effects in phonon-based crystal detectors used for dark matter searches.
\newblock \emph{Phys. Rev. D}, 109\penalty0 (11), 2024.
\newblock ISSN 2470-0029.
\newblock \doi{10.1103/physrevd.109.112018}.

\bibitem[Bhattacharyya et~al.()Bhattacharyya, Kelsey, Lamberson, Monteiro, Tenpas, Toback, and Zheng]{Bhattacharyya2026}
R.~Bhattacharyya, M.~Kelsey, W.~Lamberson, D.~Monteiro, N.~Tenpas, D.~Toback, and L.~Zheng.
\newblock Private Communication.
\newblock G4CMP Technical Meeting on July 9th, 2026.

\bibitem[Kaplan et~al.(1976)Kaplan, Chi, Langenberg, et~al.]{KaplanPairBreaking}
S.~B. Kaplan, C.~C. Chi, D.~N. Langenberg, et~al.
\newblock Quasiparticle and phonon lifetimes in superconductors.
\newblock \emph{Physical Review B}, 14\penalty0 (11):\penalty0 4854--4873, 1976.
\newblock \doi{10.1103/PhysRevB.14.4854}.

\bibitem[Baldi et~al.(2016)Baldi, Cranmer, Faucett, et~al.]{Baldi_2016}
P.~Baldi, K.~Cranmer, T.~Faucett, et~al.
\newblock Parameterized neural networks for high-energy physics.
\newblock \emph{Eur. Phys. J. C}, 76\penalty0 (5), 2016.
\newblock ISSN 1434-6052.
\newblock \doi{10.1140/epjc/s10052-016-4099-4}.

\end{thebibliography}

\appendix
%\section{Data set description}
%\mz{I think it would be helpful to have a table eg Table \ref{tab:scans} that gives each scan that was done an ID and identifies the voltage, scan type (from above list) and scan time (whether it was coarse or fine). This will make it easier to reference which data is being used for particular studies}
%\begin{table}[]
%\caption{Scans performed with this MEMS setup}
%\label{tab:scans}
%\begin{tabular}{l|l|l|l|l}
%ID & Voltage & LED $\lambda$ & Scan type & Scan length (days) \\ \hline
% & 100 & 625 & Fine & 10 \\
% & 50 & 625 & Coarse  & 1 \\
%  & 0 & 625 & Fine  & 15 (with some interruptions)
%\end{tabular}
%\end{table}

%\section{Hardware Description}

%\nk{More details on MEMS calibration system and comparison of v2 vs v3 performance}

\section{Data Quality}
\label{sec:data_sel}
\subsection{Data Selection and Correction}

%\adp{Section frozen to send out to CDMS.} 

Here, we describe the event selection cuts and post-acquisition corrections applied to the MEMS-based calibration data to remove poor quality events resulting from environmental or other noise sources. While the exact cut values appropriate for a given data set varied slightly with detector bias and scan settings, the basic approach taken for all three data sets was the same.

An \textbf{\textit{off-chip cut}} was used to ensure that only direct-hit (on the detector surface) LED photon events were included in the final analysis. Off-chip events, such as those due to photons striking the rounded corners or edges of the detector mount window, were readily identified (and vetoed) by generating a heatmap from the summed and subtracted QET pulse amplitudes for the inner and outer channels. %In Fig. \ref{fig:off_chip} we show a heatmap for the summed QET channel pulse amplitudes (on an event-by-event basis), as well as a heatmap of the final distribution of calibration events remaining in the data set after the ``off-chip'' cut was applied.

%\begin{figure*}
%    \centering
%    \includegraphics[width=0.32\linewidth]{figs/cut_defs/sum_heatmap.png}~
%    \includegraphics[width=0.32\linewidth]{figs/cut_defs/on_chip_cut.png}~
%    \caption{Heatmap of the sum of signal amplitudes for the two NFC detector channels (\textbf{left}), and of the full distribution of summed events remaining after the application of the ``off-chip" cut (\textbf{right}). Distinct physical features clear in both images include: the rounded corners of the detector holder, the detector edges, wire bonds (small stripes at the top), and cigarette paper (used for electrical isolation) that obscures the bottom left corner of each image.}%\by{need to keep aspect ratio correct for the photo}}
%    \label{fig:off_chip}
%\end{figure*}

A \textbf{\textit{duplicate event cut}} was used to remove single events that were accidentally recorded twice. This acquisition error was caused by an edge case in the offline trigger software. Such duplicate events were identified using an `absolute timestamp', defined as the sum of the recorded unix time stamp and a more precise trigger time of the event. Using this cut, the second instance of any single event that had the same absolute timestamp was cut from the full analysis chain.
%The mean baseline current in the pre-pulse region is a measurement of the quiescent TES current at a given bias point. Fluctuations in mixing chamber temperature or parasitic loads can shift the TES bias point, which consequently shifts the baseline current. Changing bias points change the TES response and spreads the amplitude that was measured. 

\begin{figure*}
    \centering
    \includegraphics[width=0.9\linewidth]{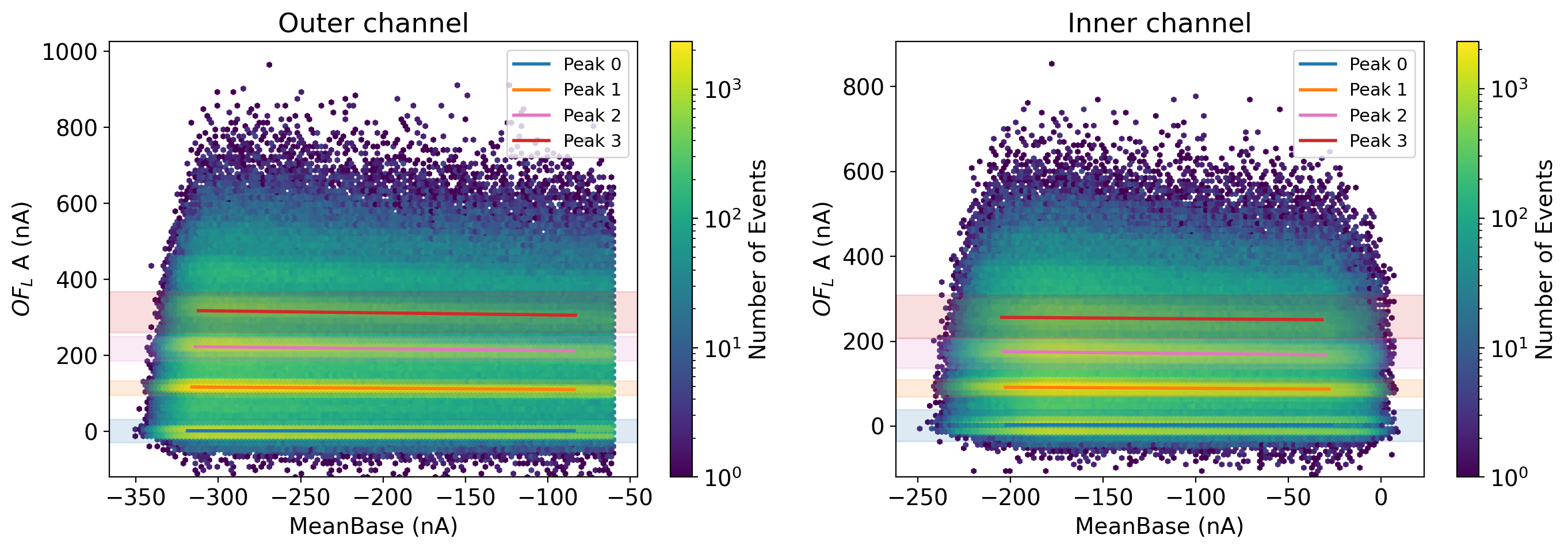}
    \caption{Plots of the baseline-corrected optimum filter amplitude vs. average baseline value for the outer (\textbf{left}) and inner (\textbf{right}) NFC QET channels. The colored horizontal bands shown ($\pm2\sigma$) correspond to different integer numbers of electron-hole pairs detected: 0 (blue), 1 (orange), 2 (green) and 3 (red).} %\nk{This should be part of an appendix on data reduction and correction - too detailed for main text.}}
    \label{fig:baseline_corr}
\end{figure*}

A \textbf{\textit{pre-pulse baseline correction}} factor was computed for each event to produce the ``flattened'' pulse height vs. average baseline level plot shown in Fig. \ref{fig:baseline_corr}. Raw pulses were fit using an optimal filter analysis with a template of $\sim$400 - 500 pulses for 0~V and $\sim$1500 pulses for HV data. The optimal filter amplitudes were then analyzed using histograms to identify event populations ($\pm2\sigma$) corresponding to integer numbers electron-hole pairs (0,1,2,3). The results showed an approximate linear correlation between pulse height and mean baseline, which  was effectively removed to ``rotate'' the plotted data and show the quantized e-h peak distributions as horizontal bands.
Once the baseline is corrected, a \textbf{\textit{pre-pulse baseline cut}} is applied. This is done by examining the distribution of baseline events. These tended to be non-Gaussian, and so a 3$\sigma$ cut was defined using the full width half maximum (FWHM) of the distributions to calculate the standard deviation (using the fact that FWHM = 2.355$\sigma$).

% \begin{figure}
%     \centering
%     \includegraphics[width=0.9\linewidth]{figs/cut_defs/baseline_cut.png}
%     \caption{Baseline distribution for the inner channel for 0V data. The red line indicates the cut value that was calculated from $3\sigma$ of the first peak.} %\nk{Also move to data quality appendix.}}%\by{We state other stuff in {$\sigma$}, so should we not do that here, too?}}
%     \label{fig:baseline_cut}
% \end{figure}
%for each mono-energetic peak in the HVeV data by examining the distribution of events in amplitude vs. pre-pulse baseline - see Fig. \ref{fig:baseline_corr}. Each peak was fit to a Gaussian, and the events within 2$\sigma$ are collected and an additive correction applied to produce zero linear correlation with the mean baseline. \mz{This process is a little opaque to me. I added some plots in trying to flesh it out but I think we need more detail.} \hf{Yeah that's fair, I should add: The slope derived from each peak is then fitted to a line so that the correction factor is interpolated to have no discontinuity between populations selected to be part of a peak and the events that are between peaks. (I added a plot below)}

A \textbf{\textit{goodness-of-fit $\chi^2$ cut}} was applied to identify and select events with good fit to template. Events kept are within 3 $\sigma$ of the peak (also defined using FWHM) of the $\chi^2$ distributions). 

\begin{figure}[!htbp]
    \centering
    \includegraphics[width=3in]{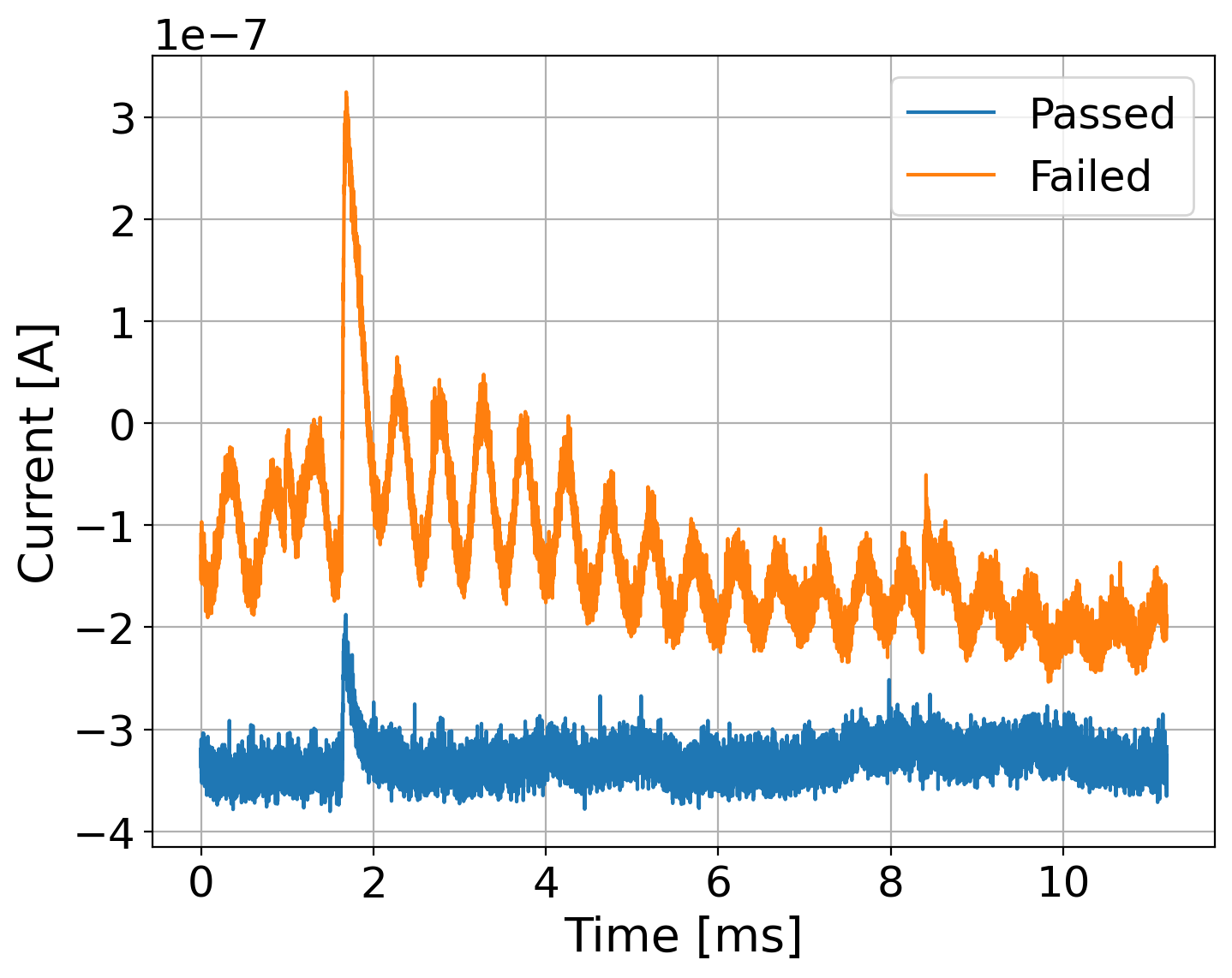}
    \caption{An example of raw event traces that passed/ failed the data quality cuts.} 
    \label{fig:good_bad_trace}
\end{figure}

See Fig. \ref{fig:good_bad_trace} for an example of traces that passed/ failed the cuts listed above. 

An \textbf{\textit{HV correction}} was also used for HV data sets to mitigate effects of space charge accumulation in the detector substrate. By fitting the observed pulse height spectra with the detector response model described in Section \ref{sec:energy_cal}, we were able to correct for space charge effects and adjust the OFL amplitudes such that the post-correction amplitude values reflected what the signal amplitude would have been at the intended 100~V bias (see Appendix \ref{app:HV_decay}).

%For example, the 100 V data set was collected continuously over a period of $\sim$ 2 weeks, which lead to a measurable degradation of detector response. By fitting the observed pulse height spectra with the detector response model described in Section \ref{sec:energy_cal} we were able to derive an ``effective HV bias'' for each data file. We then applied a multiplicative correction to the mean OFL amplitudes such that the post-correction amplitude values reflected what the signal amplitude would have been at the intended 100~V bias (see Appendix \ref{app:HV_decay}). 

In terms of spatial position, the maximum scanning area of 3~cm $\times$ 3~cm (at the focal length of the unit) corresponds to a MEMS control unit (MEMS V) input of $-1$ to $1$. To convert the X/Y unit of the data obtained to physical length, we take the span in X/Y in our data after the on-chip cut  described above and define that to be 10~mm (the physical width of our detector). From this, we arrive at a conversion of:

\begin{table}[htbp]
\centering
% This forces the tabular to be exactly \columnwidth wide
\caption{Conversion factors for translating MEMS driver voltages into physical displacement units at the detector plane.}
\begin{tabular*}{\columnwidth}{@{\extracolsep{\fill}} l c r } 
\hline
\textbf{Conversion} & \textbf{0V} & \textbf{100V} \\ \hline
X (mm/ $\Delta$ V)               & 16.89         &        16.89               \\ 
Y (mm/ $\Delta$ V)               & 15.24        &     15.63                \\ \hline
\end{tabular*}
\end{table}

\subsection{High Voltage Degradation}
\label{app:HV_decay}

\begin{figure}[!htbp]
    \centering
    \includegraphics[width=3in]{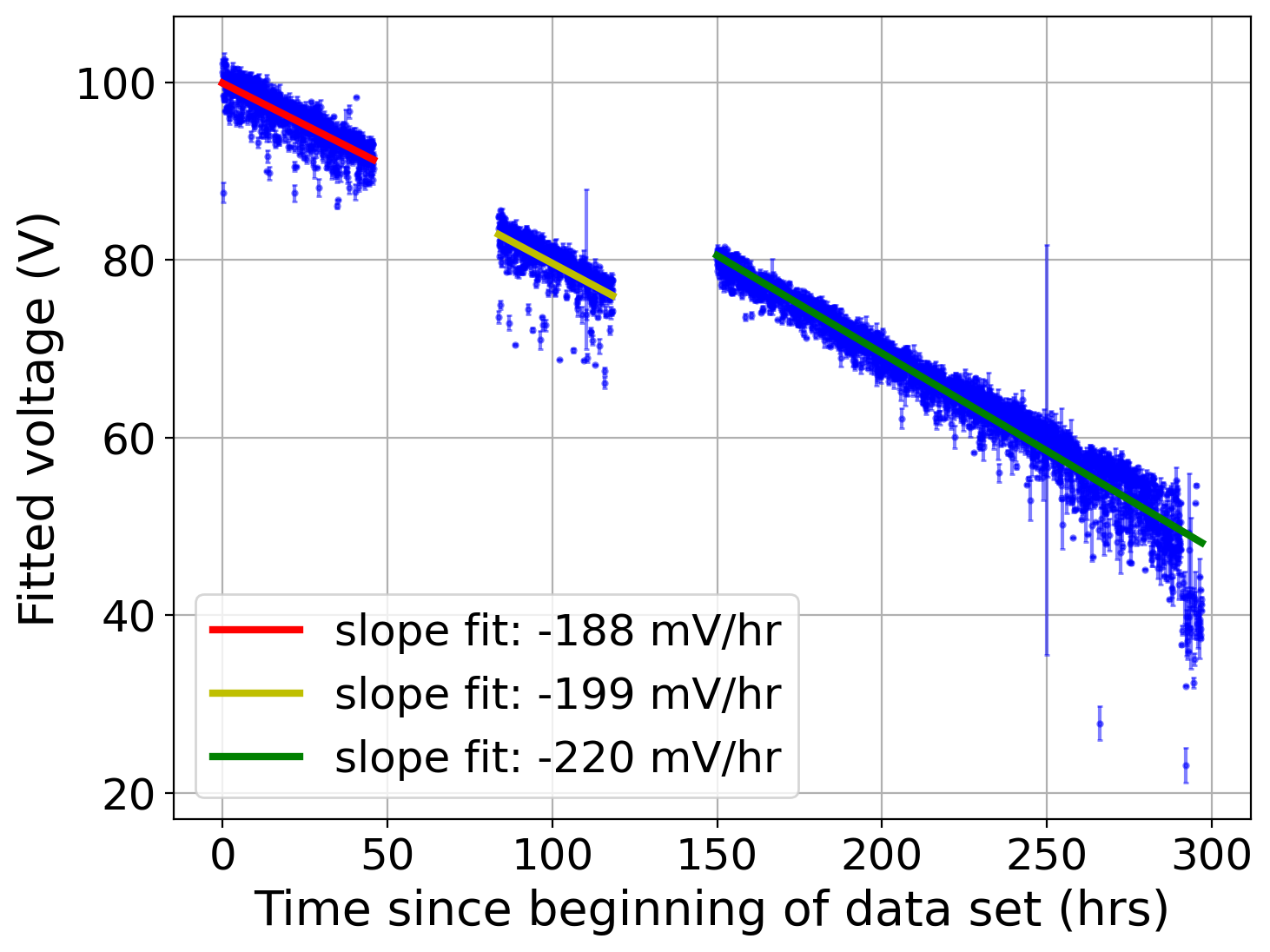}
    \caption{Fitted ``equivalent'' high voltage across data sets taken sequentially. The fit is broken down into three section due to unexpected interruptions in data taking. The x-axis here corresponds to $\sim$2 weeks.}
    \label{fig:HV-fits}
\end{figure}

During the 100~V fine scan data taking, our detector was continuously biased and operated for around 15 days with only one small unplanned warm-up in this duration. During the subsequent data processing, we noticed a decline in average OF amplitude over time. After the data collection was completed, we saw evidence that this long duration of HV bias had polarized our detector by trapping ionized charges, effectively reducing the applied HV bias. Therefore, instead of assuming the true bias voltage was consistently 100~V, we repeat the CTII fitting described in Section \ref{sec:energy_cal} assuming constant second-order calibration factors derived from the beginning of the data set, and fitted for the “equivalent” voltage bias instead. From the fit results, we clearly see a steady decline of “equivalent” HV voltage over time (see Fig. \ref{fig:HV-fits}). Quantitatively, over the first 5-6 days of uninterrupted bias at 100~V, we saw the “equivalent voltage” drop from 100~V to around 80~V. This rate of build up is not in contradiction with it being a result of trapped charges.

To account for this effect in the 100~V data set, we derived linear fits to the ``equivalent'' HV over the progression of data taking. Based on those fits, we then applied a multiplicative correction factor to the mean OFL amplitudes to both channels in each file. For data with a high HV bias, this factor is $\alpha \approx \frac{V_{\rm applied}}{V_{\rm equivalent}}$. 

This correction allowed us to include more data sets in our analysis and was accounted for in our 2D amplitude heatmaps and calculations of the overall phonon collection efficiency. 

\subsection{Detector resolution}

\begin{figure}[!htbp]
    \centering
    \includegraphics[width=3in]{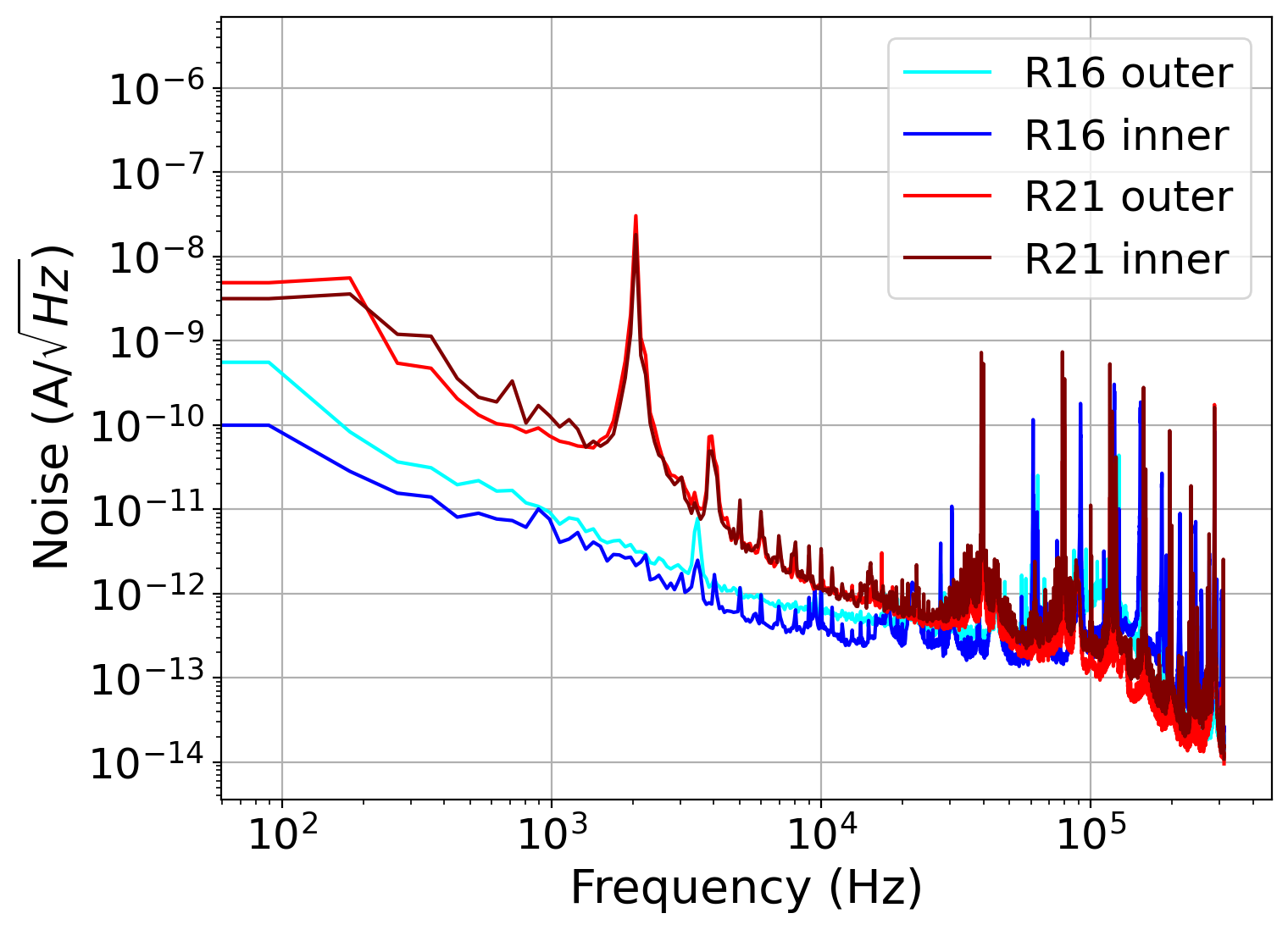}
    \caption{A comparison of the power spectral density (PSD) noise profile of HV data used in this paper (Run 21) vs. data used for previous characterization \cite{kennard26} (Run 16).} 
    \label{fig:PSD_comp}
\end{figure}

The fitted resolution of 100V data show in Fig. \ref{fig:ct_ii_probabilities} is notably worse than that reported for the same device previously (0.90 $\pm$ 0.02 eV \cite{kennard26}) due to significantly worse noise conditions. As show in Fig. \ref{fig:PSD_comp} , the noise Power Spectral Density (PSD) of the data run in this paper (Run 21) is an order of magnitude higher in the low frequency signal region than that of the previous data (Run 16). Given our noise and pulse templates, we can derive a predicted theoretical resolution of 7.48 / 7.54 nA (inner / outer channel), or 3.54 / 3.57 eV given our 100V calibration.

\section{Comparing simulations with data}
\label{apdx:sim2data}

\begin{figure}
    \centering
    \includegraphics[width=2.5in]{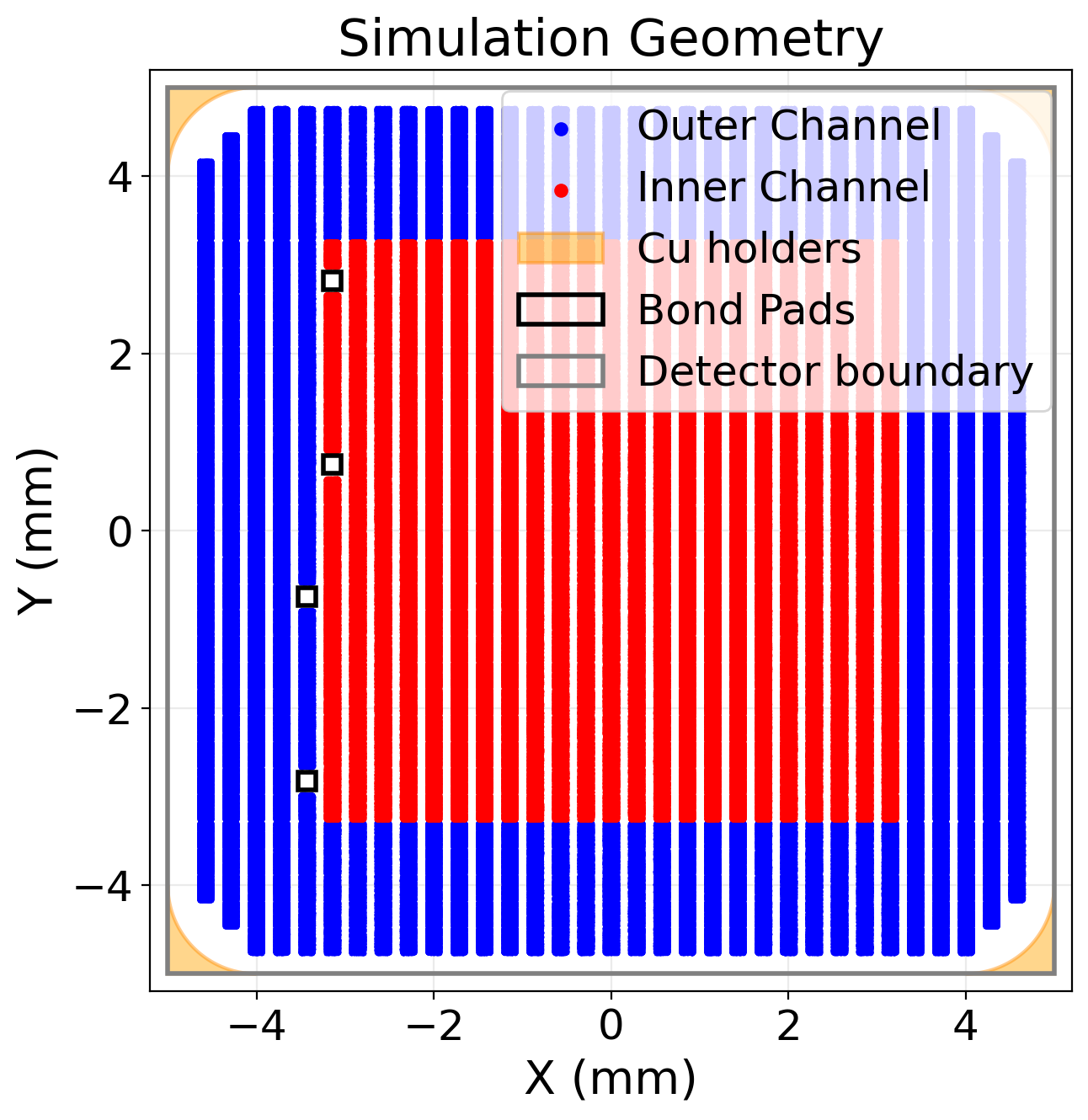}
    \caption{The simulation geometry demonstrating the location of the inner and outer channel in blue and red, including the precise locations of the Al collection fins. The $\alpha$-W bond pads are shown in the black-outlined white squares while the Cu holder is demonstrated in yellow.}
    \label{fig:geom}
\end{figure}

The simulation geometry is shown Fig. \ref{fig:geom}. The inner and outer channel correspond to the geometry of the Al collection fins. The black boxes demonstrate the location of the $\alpha$-W bond pads, and the Cu holder is indicated by the yellow corners. The blue and red areas demonstrate the recorded phonon absorption locations in the outer and inner channels, respectively.

\begin{figure*}[!htbp]
    \centering
    \includegraphics[width=6in]{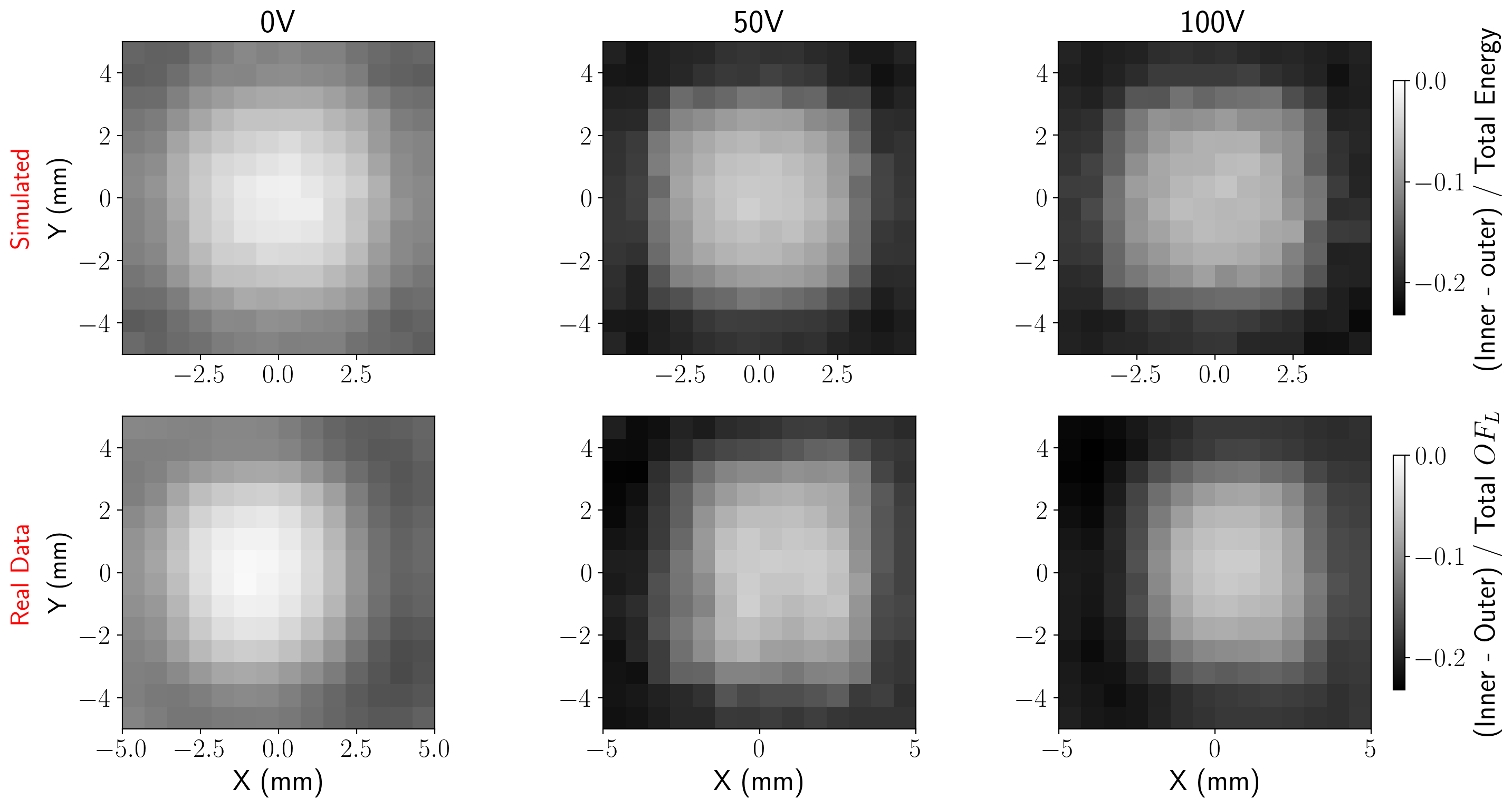}
    \caption {Two-dimensional heat maps for the difference between phonon pulse amplitudes for the inner vs. outer QET channels, for three NFC detector bias conditions (0~V, 50~V and 100~V). \textbf{Top row}: Simulation. The color scales used in the simulation plots were shifted to match the pixel averages observed in the data. \textbf{Bottom row}: Experimental data, after down-sampling to match the spatial resolution of the simulation. These plots were generated after applying the data quality cuts and corrections summarized in Appendix A.}
    \label{fig:OF_diff}
\end{figure*}

In the simulations, the number of photons emitted by the ``source'' for any one event corresponds to a Poisson distribution with $\lambda=2$ from experimental data. Additional considerations for the high voltage amplification are as follows. At 0~V bias, the electrons and holes do not have a preferential direction of travel and are assumed to produce an isotropic phonon distribution in the substrate. At non-zero bias, the charges instead produce a cone-shaped flux of phonons along their paths. %\hf{can add a nice visual of this if we have a good figure}. 
This asymmetry in phonon emission geometry, coupled with NTL phonon ``amplification'' effects results in the 50~V and 100~V plots showing higher contrasts between the inner and outer channels compared to the 0~V plot in Fig. \ref{fig:OF_diff}. 

\begin{figure}
    \centering
    \includegraphics[width=0.45\textwidth]{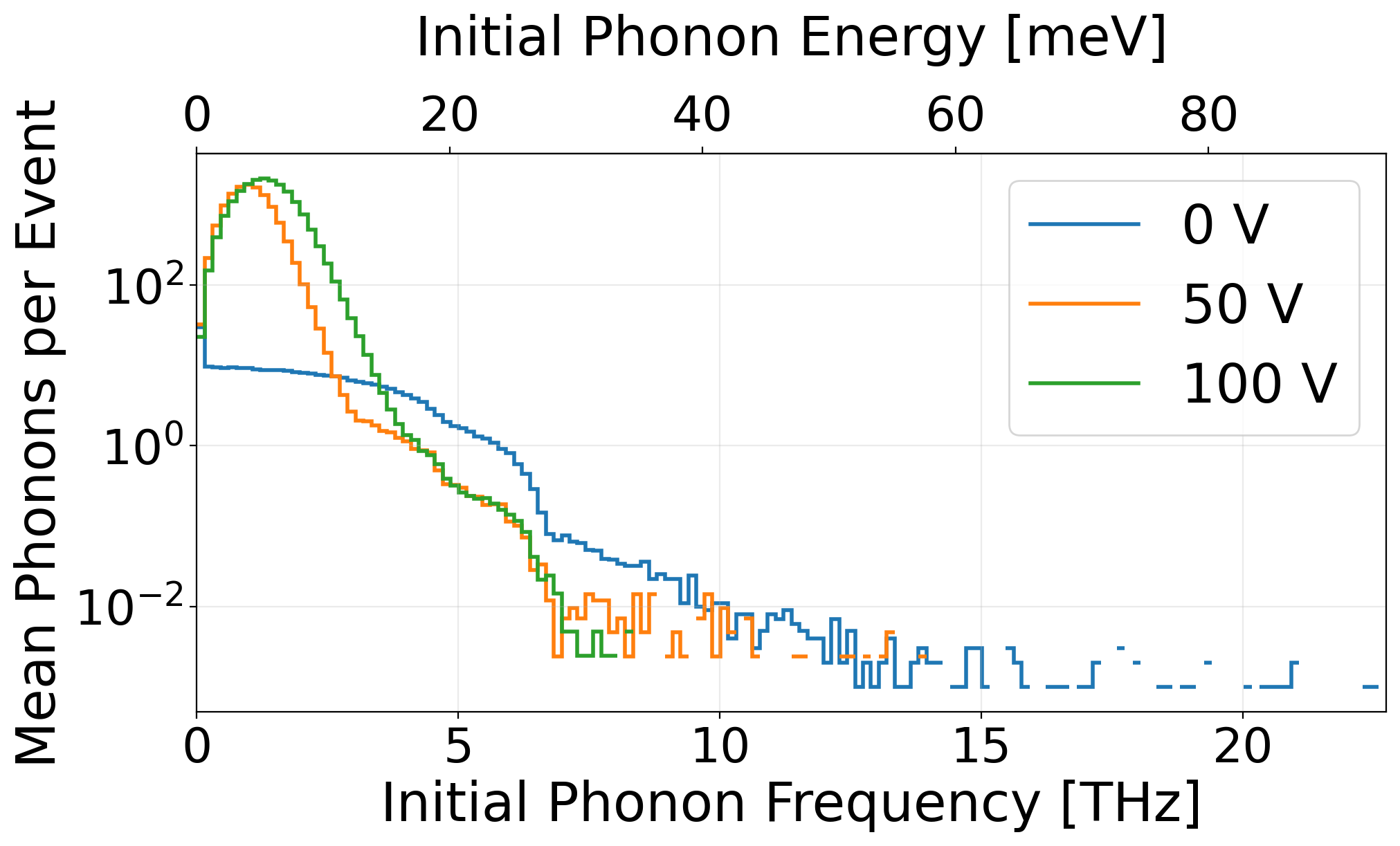}
    \caption {Initial phonon creation energy as a function of voltage showing the average histogram per event. The peaks below 7 THz are due to Luke scattering and correspond to electron and hole propagation differences that produce differing phonon energies. The broad phonon distribution that approaches higher frequencies is due to charges rapidly decelerating after excitation \cite{Bhattacharyya2026}. This contribution decreases in amplitude as the magnitude of the electric field inside the silicon increases when operating at HV.}
    \label{fig:intialPhonons}
\end{figure}

\begin{figure*}[!htbp]
    \centering
    \includegraphics[width=6in]{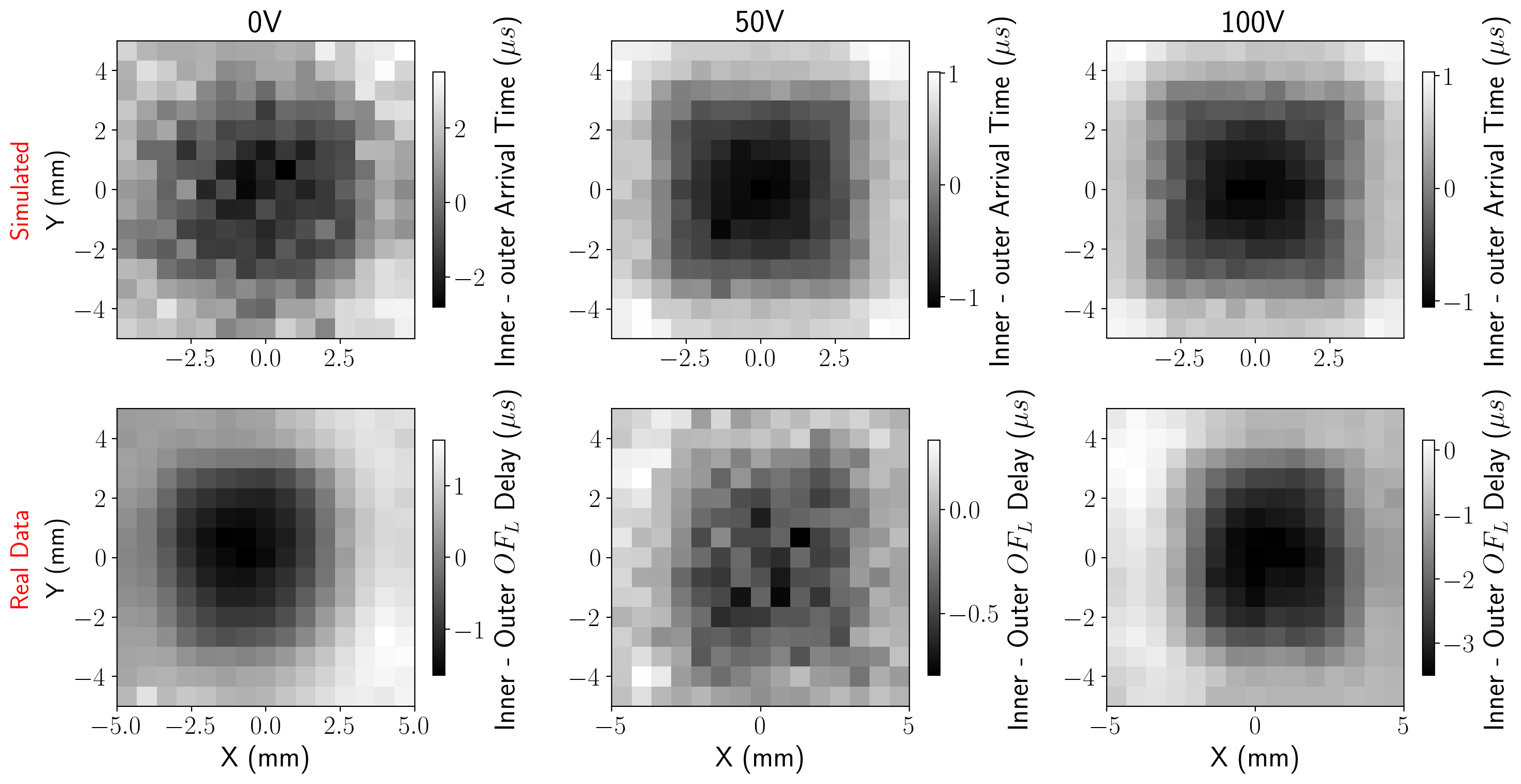}
    \caption {Two-dimensional heat maps for the difference between phonon arrival times for the inner vs. outer QET channels, for three NFC detector bias conditions (0~V, 50~V and 100~V). \textbf{Top row}: Simulation. Simulated arrival time, approximated by the time until 0.1 eV has been collected in each channel. Note that this simulation indicates that a timing resolution of $\lesssim 1~\mu$s is required to capture the position information in this device. \textbf{Bottom row:} Experimental data, after down-samplng to match the spatial resolution of the simulation. The plots were generated after applying standard data quality cuts and removing unphysical event delays recorded as $\geq 50 ~\mu$s. Note that the averaging used in these plots suggests a timing resolution that is better than the actual 1.6~$\mu$s resolution provided by our data acquisition system.}
    \label{fig:time_diff}
\end{figure*}

Similarly, this affects the phonon arrival time between the inner and outer channel based on the differences in the average path length it takes for a phonon to reach the QETs at 0~V compared to HV. The phonon arrival time is determined by the time it takes for a QET channel to reach a 0.1~eV threshold to approximate the QET response. Additionally, the fitted phonon absorption at the Al collection fins requires that the time spent by a phonon in the detector at HV is longer in order to allow for energy to be redistributed between channels to match the experimental data (Fig. \ref{fig:time_diff}). The comparison here is made to the pixel-averaged difference in OF\_L time delay between the inner and outer channel. This quantity is proportional to the phonon arrival times but is not an absolute measurement of it.

The differences in phonon absorption can be attributed to differences between the population of phonons produced at 0~V as opposed to those generated via the NTL effect at HV. At HV, the average initial energy of a phonon is half that at 0~V (Fig. \ref{fig:intialPhonons}). The two peak structure in frequencies $\leq$ 8~THz is due to differences in the propagation of electrons compared to holes in the NTL emission process. Higher-energy phonons are due to charges coming to a complete stop \cite{Bhattacharyya2026}, leading to suppression when operating at HV. The peak structure of these phonons continues to lower frequencies, resulting in the vertical offset seen in the 0~V population for the two lower-energy peaks compared to HV. While energy-dependent pair-breaking probability is included in the simulation based on established models \cite{KaplanPairBreaking}, the energy dependence of transmission at the interface is not included in the simulation or well represented in current literature for cryogenic temperatures.

\section{ML description}

This section provides a more detailed description of the machine-learning-based position reconstruction. The model is implemented as a parameterized neural network \cite{Baldi_2016}. Data collected at detector bias voltages of 0~V, 50~V, and 100~V were used for training, while the 90~V dataset was reserved as an independent test sample.

The motivation for using a parameterized neural network is that the distributions of the detector response features vary continuously as a function of the detector bias voltage. By including the voltage as an explicit input parameter, the network can learn both the voltage dependence of the detector response and the correlations among the detector features. This allows the trained model to reconstruct data collected at voltage settings that were not included in the training sample. The model inputs are the OF amplitude, pre-pulse baseline and time delay from TTL trigger of both channels along with the bias voltage of the detector.

\begin{figure*}
    \centering
    \includegraphics[width=0.45\linewidth]{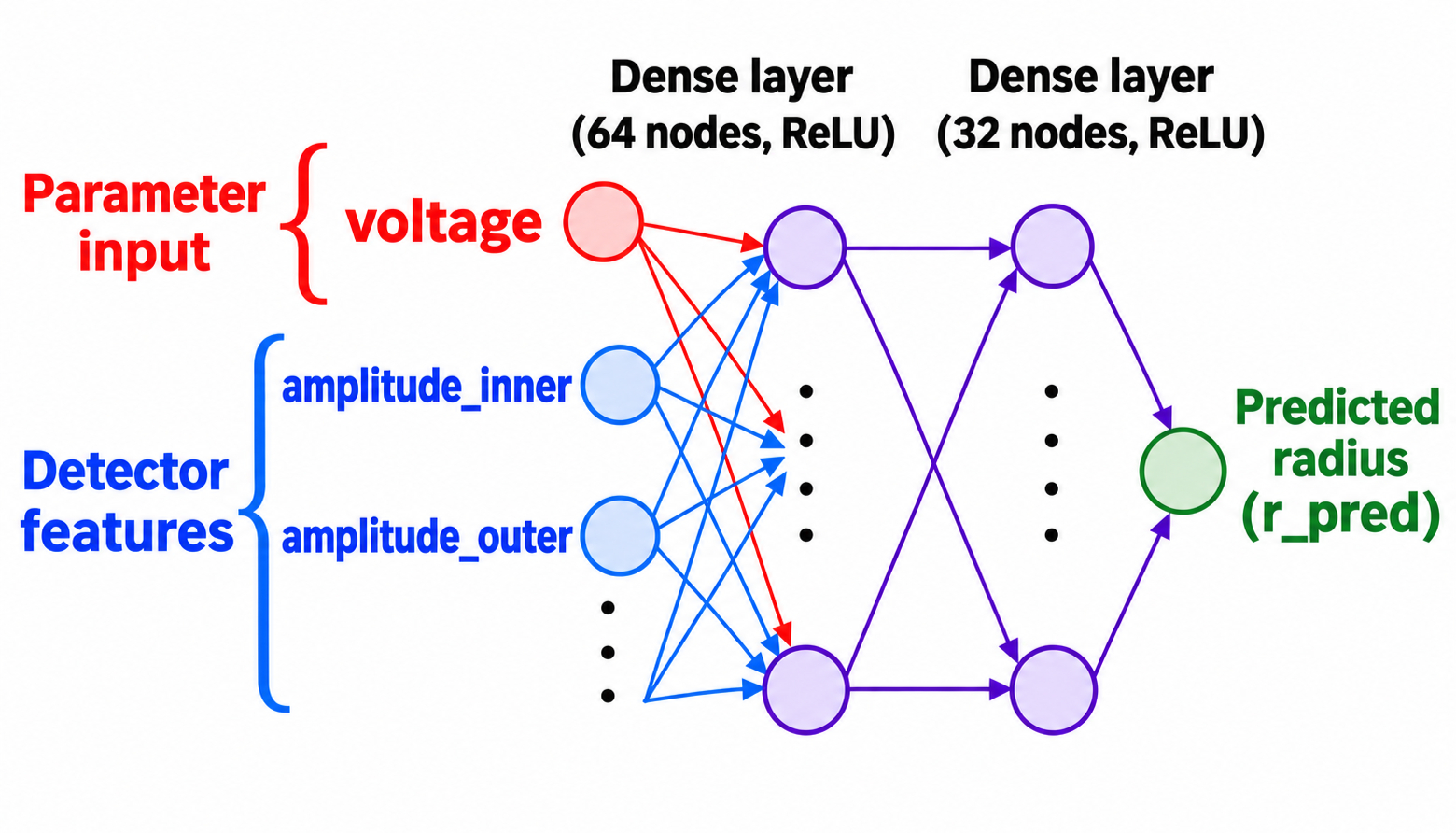}
    \hspace{10pt}
    \includegraphics[width=0.45\linewidth]{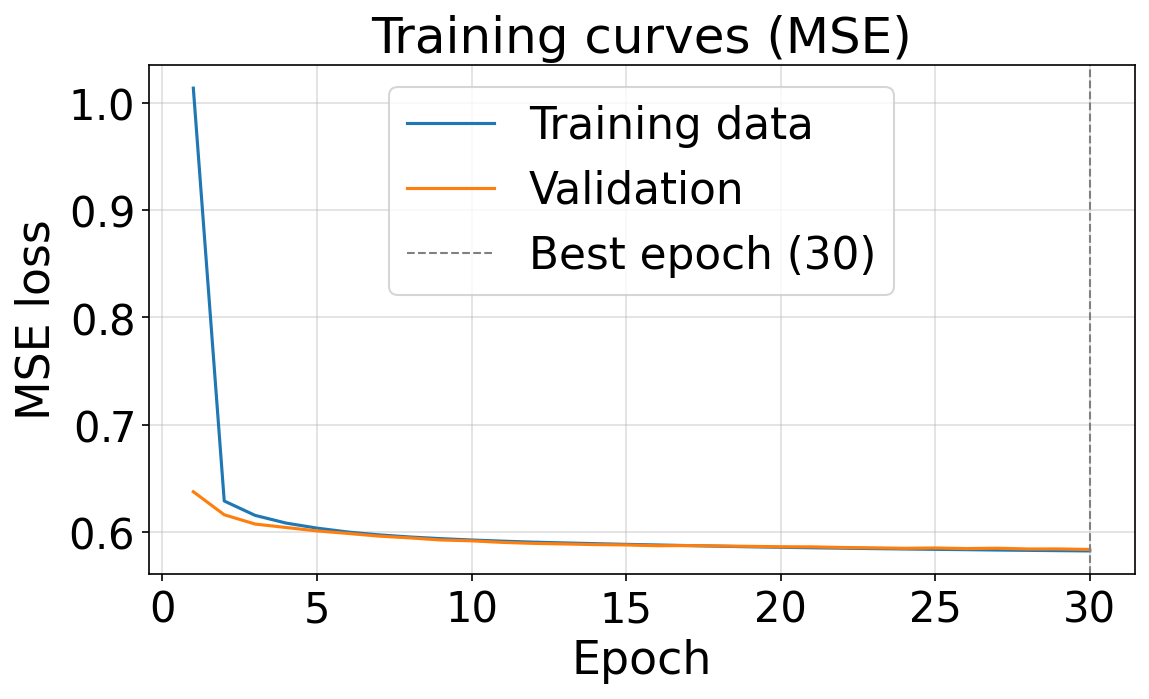}
    \caption{\textbf{Left}: Architecture of the parameterized neural network used for radial-position reconstruction. \textbf{Right}: Training and validation losses as functions of training epoch for the parameterized neural network.}
    \label{fig:nn}
\end{figure*}

The network architecture is illustrated in Fig.~\ref{fig:nn}. It consists of two fully connected hidden layers with 64 and 32 nodes, respectively, using the rectified linear unit (ReLU) activation function. The output of the network is the predicted radial position, $r_{\mathrm{pred}}$.

The training sample was formed by combining the 0~V, 50~V, and 100~V datasets. The events from the different voltage datasets were fully shuffled before training. For the 100~V dataset, only the first continuous data-taking period before the observed baseline shift was included. The same data-quality and off-chip selection criteria described in Appendix~\ref{sec:data_sel} were applied before constructing the training sample. The data used and the corresponding train/test/val split is described in Table~\ref{tab:ml_data_split}.

\begin{table}[htbp]
    \centering
    \caption{Number of events used for ML reconstruction
    at each detector bias voltage. }
    \label{tab:ml_data_split}
    \begin{tabular}{lrrrr}
        \toprule
        Bias volt& Total & Train(70\%)& Val.(15\%)& Test(15\%)\\
        \midrule
        0~V   & 1,843,497 & 1,290,448 & 276,525 & 276,525 \\
        50~V  & 493,651   & 345,556   & 74,048  & 74,048  \\
        100~V & 970,303   & 679,212   & 145,546 & 145,546 \\
        \midrule
        Total & 3,307,451 & 2,315,215 & 496,118 & 496,118 \\
        \bottomrule
    \end{tabular}
\end{table}

To prevent datasets of voltages with larger statistics from dominating the optimization, the training events were weighted such that the relevant voltage datasets are balanced. The network was trained for 30 epochs. As shown by the training curves in Fig.~\ref{fig:nn}, the training and validation losses approached stable values, with no significant sign of overtraining.

\begin{figure*}
    \centering
    \includegraphics[width=0.45\linewidth]{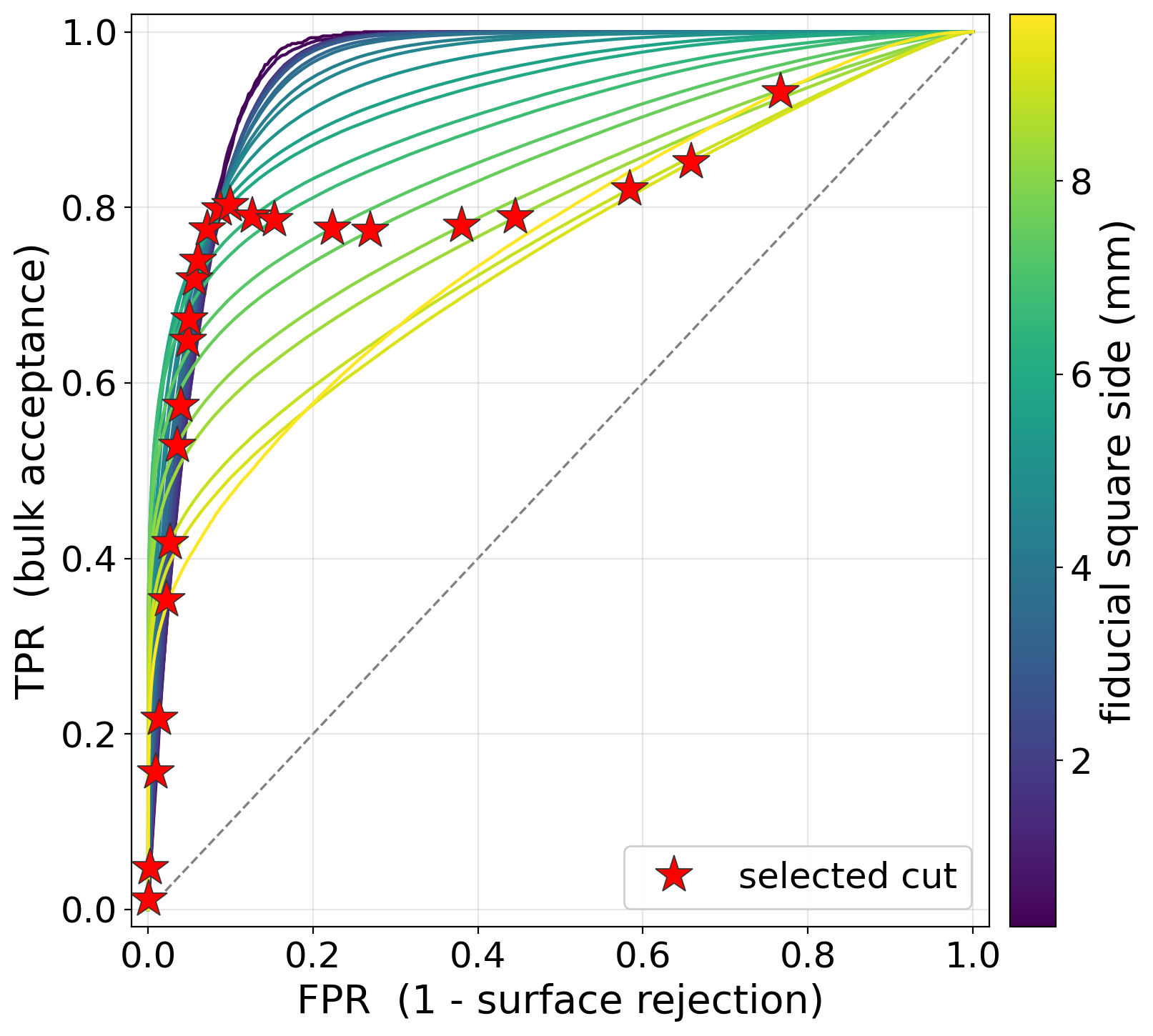}
    \hspace{5mm}
    \includegraphics[width=0.45\linewidth]{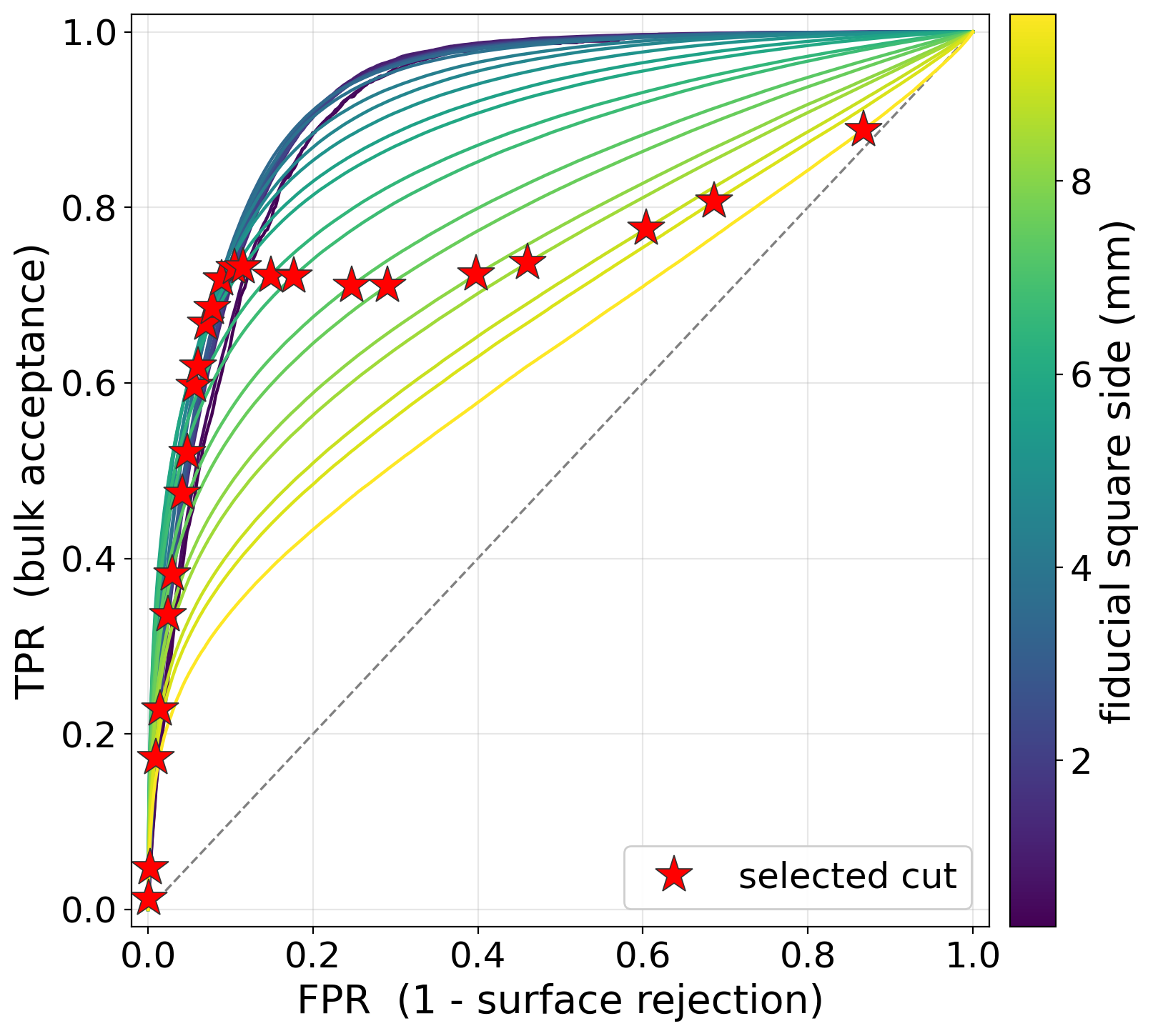}
    
\caption{Receiver operating characteristic (ROC)
curves showing true positive rate (TPR) vs. false positive rate (FPR) for ML-based fiducial selection using different
square fiducial regions at 0~V (\textbf{left}) and 100~V (\textbf{right}). Unlike Fig.~\ref{fig:ml_roc_voltage}, which uses
the physical inner/outer channel boundary, the
ground-truth event classes here are defined by
square fiducial regions of varying side lengths.
For each region, events inside the square are
classified as bulk events, while those outside
are classified as outer-region events.
The red stars indicate operating points where
the integrated passage fraction equals the
fractional detector area enclosed by the
corresponding fiducial square.}

    \label{fig:ML_roc}
\end{figure*}
The ROC curves presented in
Fig.~\ref{fig:ml_roc_voltage} use the fixed physical
boundary between the HVeV inner and outer phonon
collection channels to define `inner' and `outer' events as the `positive' and `negative' results. We want to extend this study and understand how the reconstruction performs as a function of position. This can be done by changing the boundary condition, $r_{\rm bound}$ of the radial selection cut on $r_{\rm pred}$. The ROC curve is then constructed by scanning different values of this $r_{\mathrm{bound}}$. These are shown in Fig. \ref{fig:ML_roc}.

\begin{figure}
    \centering
    \includegraphics[width=0.9\linewidth]{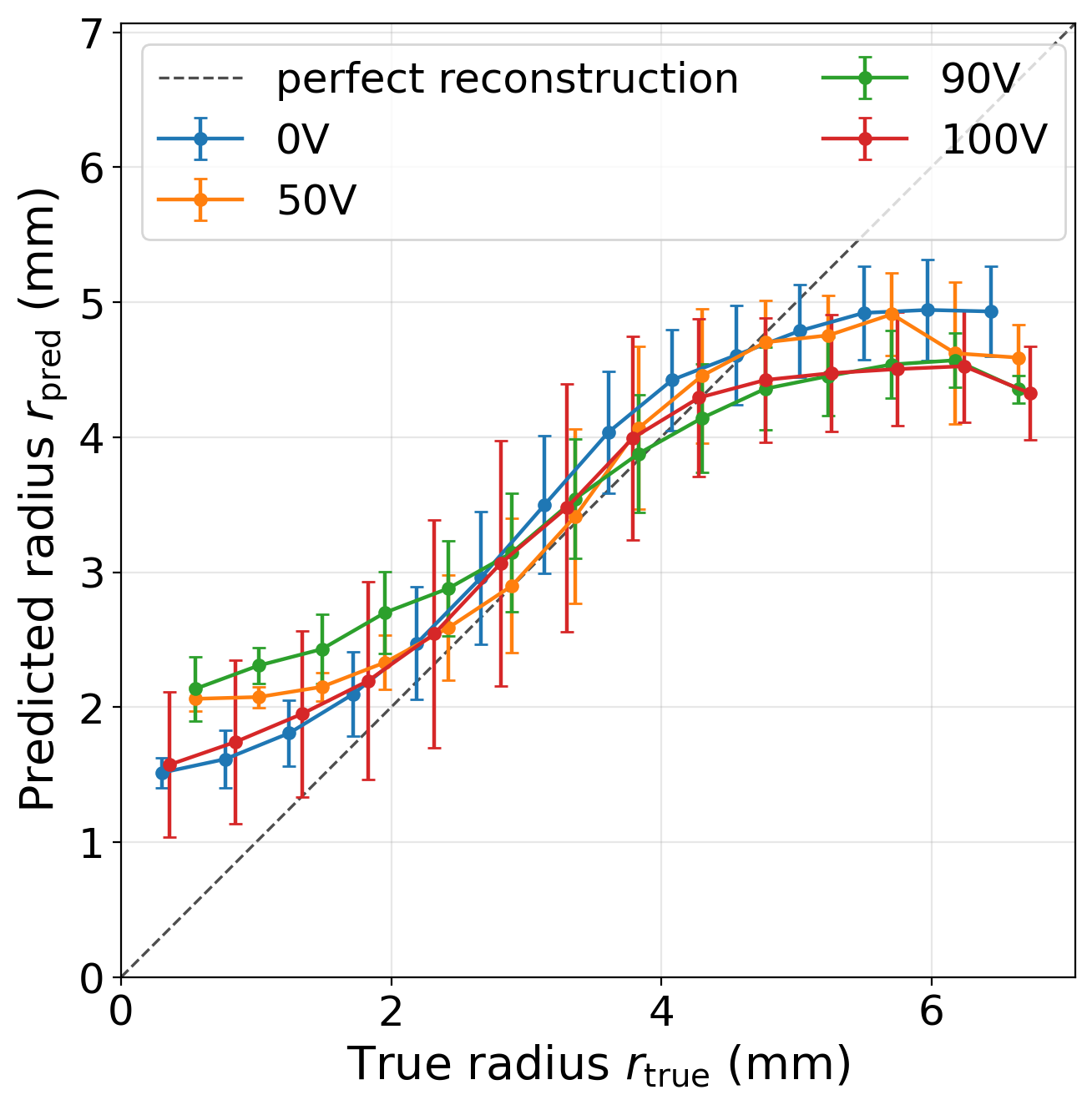}
    \caption{ Reconstructed radius by the ML model vs. the true radius of the event for 0~V, 50~V, 90~V and 100~V data. The grey dashed line is a slope 1 perfect reconstruction scenario. Here, the ML model learns the position information encoded in OF amplitude and timing parameters shown in Figs.~\ref{fig:OF_diff} and \ref{fig:time_diff} to predict a radial distance for each event with respect to the detector center.}
   \label{fig:r_pred}
\end{figure}
To plot this using the metrics defined in Sec. \ref{sec:results}, we must define a cut associated with each $r_{\mathrm{pred}}$ by selecting a point on the ROC curve. Given the effective fiducial volume will be equal to the total passage fraction of the cut, we take as the selection criteria the operating point where the integrated passage fraction is equal to the fractional area enclosed by $r_{\mathrm{pred}}$. This is indicated in Fig. \ref{fig:ML_roc} by a red star. The surface rejection efficiency will then be given by $1 - {\rm FPR}$, and the bulk acceptance efficiency is the same as ${\rm TPR}$. A comparison of the surface rejection and bulk acceptance efficiencies for the various cuts developed in this study for 0 V and 100 V data is shown in Fig.~\ref{fig:fig of merit} in Appendix \ref{app:analytic_cuts}. 

Figure~\ref{fig:r_pred} compares the reconstructed radial position with the true radial distance from the detector center. Consistent with the two-channel detector geometry shown in Fig.~\ref{fig:sum_diff}, the reconstruction performs best near the boundary between the inner and outer phonon channels, where the input observables exhibit the strongest position dependence. In this transition region, the predicted radius closely follows the true radial position. In contrast, near the detector center and outer edges, the detector response varies more weakly with position, resulting in reduced reconstruction accuracy and systematic deviations between the predicted and true radii. Consequently, the reconstructed radius is better interpreted as a position-sensitive estimator that characterizes whether an event is more consistent with the inner or outer detector region, rather than as a precise measurement of its radial position across the entire detector.  The reconstruction for the 100~V dataset has higher uncertainties, and its ROC performance is somewhat worse than that of the lower-voltage datasets. This degradation is attributed to the higher noise level and the observed baseline shift in the 100~V data.

More generally, this parameterized-network approach can be extended by including additional detector operating parameters as inputs (e.g. temperature and bias point). This would allow the reconstruction model to learn the detector response across a broader range of operating conditions and potentially reduce the need to train separate models for each detector configuration.

\label{app:ml_reconstruction}

\section{Performance of other cut parameters}
\label{apdx:results explanation}

\begin{figure*}
    \centering
    \begin{minipage}{0.45\textwidth}
        \centering
        \includegraphics[width=\textwidth]{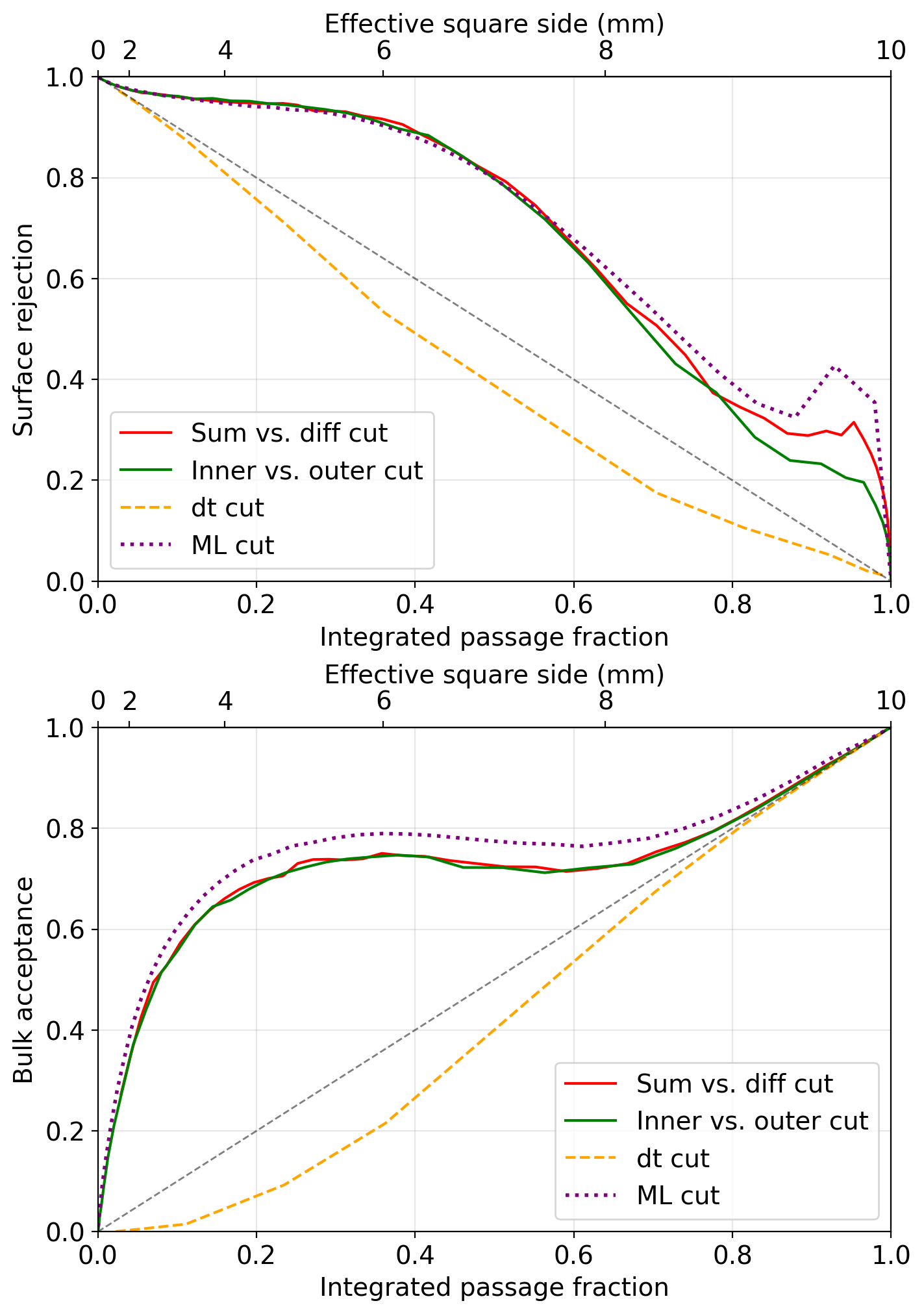}
    \end{minipage}
    \hfill
    \begin{minipage}{0.45\textwidth}
        \centering
        \includegraphics[width=\textwidth]{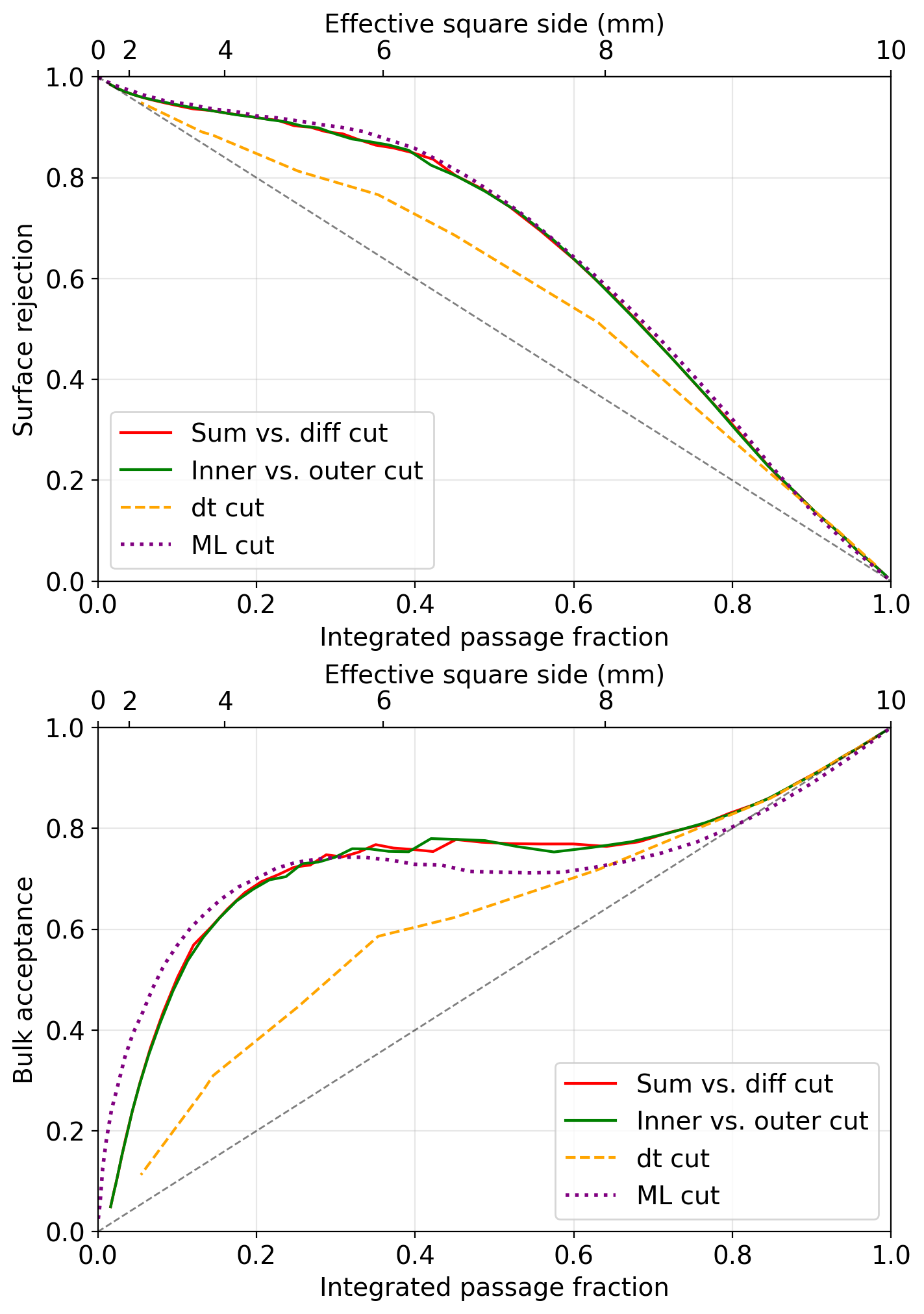}
    \end{minipage}
    \caption{\textbf{(Left)} 0~V Surface rejection (\textbf{top}) and bulk acceptance (\textbf{bottom}) as a function of integrated passage fraction and effective square side length. \textbf{(Right)} 100~V Surface rejection (\textbf{top}) and bulk acceptance (\textbf{bottom}) as a function of integrated passage fraction and effective square side length. The 100~V data here is combined over all e$^-$/h$^+$ peaks. The energy dependence of the surface rejection and bulk acceptance efficiencies is shown in Fig.~\ref{fig:in_out_ML_all}.}
    \label{fig:fig of merit}
\end{figure*}

Figure~\ref{fig:fig of merit} compares the surface rejection efficiency and bulk acceptance efficiency, as defined in Section~\ref{sec:results}, for each of the fiducial cuts summarized in Table~\ref{tab:detailed_analytic_cut_summary}.

The inner versus outer amplitude cut is functionally equivalent to the sum versus difference cut and therefore exhibits similar performance under tight cut thresholds. A modest difference in surface rejection efficiency is observed at 0~V for more permissive cuts placed near the detector edges. This is likely attributable to an effective noise reduction achieved by taking the difference between the two channel amplitudes, which enhances the position-dependent signal relative to statistical fluctuations. At high voltage, however, the large Neganov-Trofimov-Luke phonon flux dominates the edge response, diminishing the advantage of the difference-based approach.

The time-delay-based cut exhibits the poorest overall performance, a consequence of the limited timing resolution of the data acquisition system (1.6~$\mu$s). At this resolution, event-by-event discrimination is effectively binned into coarse time intervals, yielding performance only marginally better than random classification (black dotted line) at high voltage and worse than random at 0~V. While this cut may retain some ability to distinguish between events at the extreme outer and inner regions of the detector, it lacks the continuous tunability of the amplitude-based and ML-based methods for intermediate positions.

%Specifically for HVeV style detectors that has an inner and outer channel with equal area, there's a ROC with the fiducial area being the inner channel:

%\begin{figure}[!h]
%    \centering
%    \includegraphics[width=\linewidth]{figs/ROC channel boundary.png}
%    \caption{ROC curve with fiducial area equal to inner channel in 100V data.}
%    \label{fig:100V fig of merit}
%\end{figure}

\label{app:analytic_cuts}

\end{document}